\documentclass[a4paper,11pt]{article}
\newif\ifjournal
\IfFileExists{jheppub.sty}{\journaltrue\usepackage{jheppub}}{
  \journalfalse\usepackage[margin=28mm]{geometry}
  \usepackage{amsmath,amssymb}
  \usepackage[colorlinks=true,allcolors=blue]{hyperref}}
\usepackage{booktabs,mathtools,mathrsfs}
\numberwithin{equation}{section}
\DeclareMathOperator{\PE}{PE}

\DeclareMathOperator{\diag}{diag}
\newcommand{\I}{\mathcal I}
\newcommand{\abstracttext}{We study the Schur indices of four-dimensional Argyres Douglas theories engineered from semisimple irregular punctures of the Hitchin system. For type $A$, we propose a general irregular wavefunction in terms of the representation theory of the Levi subalgebra and the cyclic monodromy of the irregular puncture. We also develop a general prescription for extracting the Coulomb branch spectra of type $A$ theories directly from their puncture data. Using a heat-kernel interpretation of the wavefunction and the Coulomb branch spectrum, we obtain a local formula for the conformal central charges in terms of affine and W-algebra central charges. We also show that a large class of these theories admit a conformal gauging description directly from the proposed irregular wavefunctions. We recover known results for regular semisimple irregular punctures and perform a number of non-trivial checks of our proposal. Finally, we discuss the generalization to type $D$ theories.}
\title{Schur indices of Argyres Douglas theories from semisimple irregular punctures}

\author{Peihe Yang}
\affiliation{Yau Mathematical Sciences Center, Tsinghua University, Beijing 100084, China}
\emailAdd{peiheyang@mail.tsinghua.edu.cn}
\abstract{\abstracttext}
\begin{document}
\maketitle
\ifjournal\else\begin{abstract}\abstracttext\end{abstract}\tableofcontents\clearpage\fi

\section{Introduction}

A large class of four-dimensional $\mathcal N=2$ superconformal
field theories (SCFTs) can be constructed by compactifying the
six-dimensional $(2,0)$ theory on a sphere with one irregular
puncture and at most one regular puncture
\cite{Bonelli:2011aa,Xie:2012hs,Xie:2017vaf,Xie:2017aqx}.
These theories are usually called Argyres Douglas (AD) theories \cite{Argyres:1995jj}.
Many properties of an AD theory can be determined from the data
specifying the punctures.  Their low-energy geometry is described by the associated
Hitchin system, whose spectral curve gives the
Seiberg--Witten curve
\cite{Gaiotto:2009hg}.
We focus on irregular punctures for which the leading
coefficient of the Higgs field is semisimple.

To any 4d $\mathcal N=2$ SCFT one can associate a two-dimensional
vertex operator algebra (VOA), and the Schur index of the 4d
theory corresponds to the normalized vacuum character of the VOA \cite{Beem:2013sza}.
For class $S$ theories \cite{Gaiotto:2009we}, the Schur index can be computed using
a two-dimensional topological field theory (TQFT)
\cite{Gadde:2011ik,Gadde:2011uv}.
In this description, one associates a wavefunction with each
puncture and computes the index by summing over representations
of the underlying Lie algebra. This approach has been extended
to AD theories by introducing irregular wavefunctions
\cite{Buican:2015ina,Song:2015wta,Buican:2017uka,
Song:2017oew,Xie:2019zlb}.
The wavefunctions are known for several classes of irregular
punctures, including regular semisimple punctures of
integer slope and those giving rise to VOAs at boundary
admissible levels. In general, however, the leading coefficient
of the irregular puncture can have degenerate eigenvalues,
and the residue can be specified by a nontrivial nilpotent
orbit. We would like to find a wavefunction which incorporates
these more general data.

We mainly consider theories of type $A$. An irregular puncture
is specified by a slope $k/b$, with $\gcd(b,k)=1$, together with
the polar and residue data. We write $P=b+k>0$.
On the ramified cover of degree $b$, the eigenvalues of the
leading coefficient are grouped into a zero block and several
nonzero cyclic orbits. Following
\cite{Xie:2017vaf,Xie:2017aqx}, one can describe such a theory
using a sphere with colored punctures. The red puncture
corresponds to the regular puncture, the blue puncture to
the zero block, and each black puncture to a nonzero cyclic
orbit. Each puncture is labeled by a partition.
The higher polar coefficients and the residue on the cover
are specified by partitions $\eta$ and $\eta_1$, respectively,
which can be read off from the colored punctures.

Our starting point is the observation that the exponent of $q$
in the irregular wavefunction of Buican and Nishinaka
\cite{Buican:2015ina,Buican:2017uka} can be written as the
difference of the quadratic Casimirs of the Lie algebra and
its Cartan subalgebra. The Cartan subalgebra is precisely the
centralizer of the leading coefficient of a regular semisimple
irregular puncture. For a general semisimple irregular
puncture, we propose to replace the Cartan subalgebra by
the corresponding Levi subalgebra. Furthermore, for a
fractional slope one needs to take into account the cyclic
monodromy on the cover. We are thus led to the following
proposal for the irregular wavefunction:
\begin{equation}
\Psi_\lambda^{\rm irr}(q,g)
=
K_{\rm irr}(q,g)\,
\operatorname{Tr}_{V_\lambda}
\left[
Sg\,q^{\frac{P}{b}
(\widehat C_{\mathfrak g}
-\widehat C_{\mathfrak l_{\rm cov}})}
\right],
\end{equation}
where $S$ is cyclic monodromy, $g$ is the flavor
insertion, and $\mathfrak l_{\rm cov}$ is the Levi subalgebra
on the cover. The factor $K_{\rm irr}$ is determined by the
partitions of the blue and black punctures.
The trace can be computed by decomposing $V_\lambda$ into
representations of the Levi subalgebra and taking into account
the action of $S$ on the branching spaces. 

We also give a prescription for computing the Coulomb branch
spectrum from the colored punctures. The red puncture determines
the allowed monomials in the SW curve, while the blue and black
punctures impose further constraints on their coefficients.
The Coulomb branch spectrum is obtained by counting the
independent deformations of scaling dimension greater than one.

Another result of this paper concerns the conformal central
charges of these theories. The representation sum appearing
in the Schur index admits a heat-kernel interpretation when
all the colored punctures are full. This allows us to compute
the growth function of the Schur index from the short-time
behavior of the heat kernel. Together with the Coulomb branch
spectrum, one can then compute the central charges $a$ and $c$.
We find that, under certain conditions, the central charge of
the Schur VOA is given by a sum of the central charges of
affine VOAs and Heisenberg VOAs associated with the colored
punctures. For partially closed punctures, the corresponding
affine VOAs are replaced by their quantum Drinfeld--Sokolov
reductions, assuming that the change in the growth function
is accounted for by the Goldstone hypermultiplets.
It would be interesting to understand whether this relation
can be explained by a conformal embedding of the corresponding
VOAs.

Many AD theories admit weakly coupled descriptions in terms
of conformal gauging of other AD theories
\cite{Beem:2023ofp}.
We show how such descriptions arise from our irregular
wavefunction.  This gives a decomposition of the Schur index into
a gauge integral involving the indices of smaller theories.
The flavor central charges of the intermediate
punctures also satisfy the condition for conformal gauging.
In this way, one can identify possible gauging descriptions
directly from the irregular data.

We perform a number of checks of our proposal. For regular
semisimple irregular punctures, we recover the known
irregular wavefunctions in the integer-slope and boundary
admissible cases, as well as the known growth functions.
For more general irregular punctures, we test our formula
using different constructions of the same 4d theories.
Finally, we discuss the generalization to type $D$.
For odd covering degree, the construction of the irregular
wavefunction is similar to that of type $A$.
For even covering degree, however, a cyclic eigenvalue orbit
can be mapped to itself under orthogonal duality.
The monodromy then acts by a nontrivial automorphism of the
Levi subalgebra, and one also needs to specify its lift to
the spin group. We discuss these issues and leave the
construction of a general wavefunction at even covering
degree for future work.

The paper is organized as follows. In section~\ref{sec:A},
we review the construction of AD theories and the TQFT
description of the Schur index, propose the irregular
wavefunction for type $A$, and give a prescription for
computing the Coulomb branch spectrum.
In section~\ref{sec:checks}, we test our proposal, study the
conformal central charges, and derive the Schur index
identities associated with conformal gauging.
The generalization to type $D$ is discussed in
section~\ref{sec:D}.

\section{Schur indices of type \texorpdfstring{$A$}{A}
Argyres Douglas theories}\label{sec:A}

\subsection{Review of Schur TQFT formula}

For a four-dimensional $\mathcal N=2$ SCFT, the Schur index is defined by
\begin{equation}
 \I(q,a)=\operatorname{Tr}_{\mathcal H_{\rm Schur}}
 (-1)^F q^{E-R}a^{\boldsymbol f},
\end{equation}
where $E$ is the scaling dimension, $R$ is the Cartan charge of $SU(2)_R$, and
$\boldsymbol f$ are the flavor charges. A useful way to compute the Schur index of
class S theories \cite{Gaiotto:2009we} is to use a two-dimensional TQFT on the
compactification surface \cite{Gadde:2011ik,Gadde:2011uv}. For a genus-$g$ surface with $n$ regular
punctures, one has
\begin{equation}
 \I_{g,n}(q;a_1,\ldots,a_n)=
 \sum_{\lambda\in P_+(\mathfrak g)}
 C_\lambda(q)^{2g-2+n}\prod_{i=1}^{n}
 \psi_\lambda^{f_i}(q,a_i),
 \label{eq:regular-tqft}
\end{equation}
where $P_+(\mathfrak g)$ is the set of dominant integral weights of $\mathfrak g$, $C_\lambda$ is the
structure constant, and $\psi_\lambda^{f_i}$ is the wavefunction associated with the
$i$-th puncture.

The data of a regular puncture is an embedding $\rho_f:\mathfrak{sl}_2\rightarrow\mathfrak g$, or equivalently a
partition $f$ for type $A_{N-1}$ \cite{Chacaltana:2010ks,Chacaltana:2012zy}. Under this embedding and its
centralizer, the adjoint representation of $\mathfrak g$ decomposes as
\begin{equation}
 \mathfrak g=\bigoplus_{j\in\frac12\mathbb Z_{\geq0}}V_j\otimes R_j,
\end{equation}
Here $V_j$ is the spin-$j$ representation of $\mathfrak{sl}_2$, while $R_j$ is a
representation of its centralizer. The wavefunction of the puncture is
then given by \cite{Gadde:2011ik,Gadde:2011uv}
\begin{equation}
 K_f(q,a)=\PE\left[\frac{\sum_j q^{j+1}\chi_{R_j}(a)}{1-q}\right],
 \qquad \psi_\lambda^f(q,a)=K_f(q,a)\chi_\lambda(aq^{H_f}),
 \label{eq:regular}
\end{equation}
Here $H_f$ denotes half the Cartan generator of the $\mathfrak{sl}_2$ embedding, and $\PE$
is the plethystic exponential.

In particular, for the full puncture $f=[1^N]$ one has
\begin{equation}
 \psi_\lambda^{\rm full}(q,a)
 =
 \PE\left[\frac{q\chi_{\rm adj}(a)}{1-q}\right]
 \chi_\lambda(a).
\end{equation}
The absence of a regular puncture can be represented by a principal
puncture $f=[N]$, with wavefunction
\begin{equation}
 \psi_\lambda^{\rm prin}(q)
 =
 \PE\left[\frac{\sum_{d=2}^{N}q^d}{1-q}\right]
 \chi_\lambda(q^\rho),
\end{equation}
with $\rho$ the Weyl vector. In terms of this wavefunction, the structure
constant reads
\begin{equation}
 C_\lambda(q)
 =
 \frac{1}{\psi_\lambda^{\rm prin}(q)}.
\end{equation}

One can couple two theories by gauging the diagonal flavor symmetry of
two full punctures. The index of the resulting theory is given by the
following integral, with $d\mu(a)$ the normalized Haar measure:
\begin{equation}
 \I_{\rm glued}(q)=\int_G d\mu(a)\,
 \I_{\rm vec}(q,a)\I_L(q,a)\I_R(q,a^{-1}),\qquad
 \I_{\rm vec}(q,a)=\PE\left[-\frac{2q}{1-q}\chi_{\rm adj}(a)\right].
\end{equation}
To use the same TQFT for AD theories, one needs the
wavefunctions of irregular punctures \cite{Buican:2015ina,Song:2015wta,Buican:2017uka,Xie:2019zlb,Song:2017oew}. For a sphere with an irregular
puncture and a regular puncture $f_R$, the index is
\begin{equation}
 \I(q;a,\boldsymbol z)=\sum_{\lambda\in P_+(\mathfrak g)}
 \psi_\lambda^{f_R}(q,a)\Psi_\lambda^{\rm irr}(q,\boldsymbol z),
 \label{eq:irregular-tqft}
\end{equation}
Here $\boldsymbol z$ are the flavor fugacities of the irregular puncture. Our main
task will be to compute $\Psi_\lambda^{\rm irr}$ from the data of the irregular puncture.

\subsection{Irregular punctures and colored punctures}

We consider AD theories engineered by putting the six-dimensional $(2,0)$
theory on a sphere with one irregular puncture and at most one
regular puncture \cite{Xie:2012hs,Xie:2017vaf,Xie:2017aqx}. Let $w$ be a local coordinate vanishing at the
irregular puncture. The Higgs field has the following leading
behavior:
\begin{equation}
 \Phi=\left(\frac{T}{w^{2+k/b}}+\cdots\right)dw,
 \qquad b>0,\quad \gcd(b,k)=1,\quad P=b+k>0.
\end{equation}
It is useful to pass to the ramified cover $w=t^b$, on which the Higgs field
has the expansion
\begin{equation}
 \Phi_t=\left(\frac{T_{P+1}}{t^{P+1}}+\cdots+
 \frac{T_2}{t^2}+\frac{A_1}{t}+\mathcal O(1)\right)dt.
 \label{eq:formal-type-A}
\end{equation}
Taking the common centralizer of successively more higher polar
coefficients gives a sequence of Levi subalgebras $\mathfrak l_{P+1}\supseteq\cdots\supseteq\mathfrak l_2$. In this paper We consider the case in which all these Levi's are the same, as required by conformal invariance\cite{Xie:2017vaf,Xie:2017aqx}.

For type $A_{N-1}$, we can write the leading coefficient $T$ in the following
form:
\begin{equation}
 T=\diag\left(0_r,a_1\Xi_b\otimes\mathbf1_{m_1},\ldots,
 a_s\Xi_b\otimes\mathbf1_{m_s}\right),
 \quad \Xi_b=\diag(1,\omega,\ldots,\omega^{b-1}),
 \quad \omega=e^{2\pi i/b},
 \label{eq:leading-T-A}
\end{equation}
Here $N=r+b\sum_i m_i$, and the $a_i^b$ are distinct. The monodromy permutes the $b$
eigenspaces in each nonzero orbit. The Levi algebra on the cover is
therefore
\begin{equation}
 \mathfrak l_{\rm cov}=\mathfrak s\left(\mathfrak{gl}_r\oplus
 \bigoplus_i\mathfrak{gl}_{m_i}^{\oplus b}\right).
 \label{eq:covering-levi-A}
\end{equation}
In the coordinate $z=w^{-1}$, the leading terms of the Seiberg--Witten (SW)
curve are
\begin{equation}
 F_0(x,z)=x^r\prod_{i=1}^s(x^b-a_i^b z^k)^{m_i},
 \qquad N=r+b\sum_i m_i.
 \label{eq:curve}
\end{equation}
The scaling dimensions follow from $[x\,dz]=1$: they are $[x]=k/P$ and $[z]=b/P$.

As in the description of AD theories using an auxiliary punctured sphere
\cite{Xie:2017vaf,Xie:2017aqx,Xie:2021ewm}, we associate the following three kinds of punctures with these
data:
\begin{itemize}
 \item The red puncture is the regular puncture of the original
 Hitchin system, specified by a Nahm partition $f_R\vdash N$.
 \item A blue puncture corresponds to the zero-eigenvalue block,
 with Nahm partition $f_B\vdash r$. 
 \item Each nonzero eigenvalue orbit is associated with a black
puncture labeled by a partition $f_i\vdash m_i$.
\end{itemize}
There is no blue puncture if $r=0$. A black puncture with $m_i=1$ will be
called a simple black puncture. We use $[1^n]$ for a full puncture. Let $\eta$
be the partition of $N$ specifying the common Levi type of the higher
poles, and let $\eta_1$ be the Nahm partition for the residue on the cover.
In terms of the colored punctures these two partitions are
\begin{equation}
 \eta=[r]\sqcup\bigsqcup_i[m_i]^{\sqcup b},\qquad
 \eta_1=f_B\sqcup\bigsqcup_i f_i^{\sqcup b},
 \label{eq:eta-eta1-A}
\end{equation}
Here $f^{\sqcup b}$ denotes the union of $b$ copies of $f$. If the blue and black
punctures are all full, the irregular flavor algebra is given by
\begin{equation}
 \mathfrak f_{\rm irr}=\mathfrak s\left(\mathfrak u(r)\oplus
 \bigoplus_i\mathfrak u(m_i)\right),\qquad
 \operatorname{rank}\mathfrak f_{\rm irr}=r+\sum_i m_i-1.
 \label{eq:irregular-flavor-A}
\end{equation}

\subsection{Schur indices for general type \texorpdfstring{$A$}{A} theories}

Wavefunctions are known for regular semisimple punctures of integer
slope \cite{Buican:2015ina,Buican:2017uka} and for boundary admissible theories \cite{Song:2017oew,Xie:2019zlb,Xie:2016evu}. We would like to
generalize these formulas to the semisimple irregular data just
described. 

We first recall the wavefunction found by Buican and Nishinaka \cite{Buican:2015ina,Buican:2017uka} for a
regular semisimple puncture with $b=1$. In our notation it is given by
\begin{equation}
 \Psi_\lambda(q,z)
 =
 \frac{1}{(q;q)_\infty^{N-1}}
 \sum_{\mu\in{\rm wt}(V_\lambda)}
 m_\lambda(\mu)
 q^{P\left(C_{\mathfrak g}(\lambda)
 -\frac12(\mu,\mu)\right)}
 z^\mu,
 \label{eq:BN-wavefunction}
\end{equation}
Here $P=k+1$, and $V_\lambda$ denotes the irreducible representation of highest
weight $\lambda$, with $m_\lambda(\mu)$ the multiplicity of the weight $\mu$.

The important observation is that the exponent of \(q\) is obtained by subtracting the Cartan contribution from the quadratic Casimir of \(\mathfrak g\). The
latter is precisely the centralizer of a regular semisimple element $T$.
Using this identification of the centralizer with $\mathfrak h$, one can rewrite
\eqref{eq:BN-wavefunction} as
\begin{equation}
 \Psi_\lambda(q,z)
 =
 K_{\mathfrak h}(q)
 \operatorname{Tr}_{V_\lambda}
 \left[
 zq^{P(\widehat C_{\mathfrak g}
 -\widehat C_{\mathfrak h})}
 \right],
 \label{eq:BN-trace}
\end{equation}
where
\begin{equation}
 K_{\mathfrak h}(q)
 =
 \PE\left[
 \frac{(N-1)q}{1-q}
 \right].
\end{equation}
The operators $\widehat C_{\mathfrak g}$ and $\widehat C_{\mathfrak h}$ are the Casimirs defined using the invariant
form of $\mathfrak g$.

This form of the wavefunction makes it possible to propose a formula
when some eigenvalues of the leading coefficient coincide. The
centralizer of $T$ is then a Levi algebra $\mathfrak l$. Instead of the weight
decomposition in \eqref{eq:BN-wavefunction}, we consider the decomposition of $V_\lambda$ as a
representation of $\mathfrak l$:
\begin{equation}
 V_\lambda\big|_{\mathfrak l}
 =
 \bigoplus_\alpha
 M^\lambda_\alpha\otimes V_\alpha,
\end{equation}
where $M^\lambda_\alpha$ is the branching multiplicity space.

We can generalize the exponent in \eqref{eq:BN-trace} by using the relative Casimir $\widehat C_{\mathfrak g}-\widehat C_{\mathfrak l}$.
In the orthogonal decomposition $\mathfrak g=\mathfrak l\oplus\mathfrak l^\perp$, this is the quadratic operator
obtained from the complement of the Levi algebra. We propose the
following wavefunction for $b=1$ with full residue partitions:
\begin{equation}
 \Psi_\lambda(q,z)
 =
 K_{\mathfrak l}(q,z)
 \sum_\alpha
 c^\lambda_\alpha
 q^{P(C_{\mathfrak g}(\lambda)
 -C_{\mathfrak l}(\alpha))}
 \chi_\alpha(z),
 \label{eq:integer-slope-Levi}
\end{equation}
where $c^\lambda_\alpha=\dim M^\lambda_\alpha$ and
\begin{equation}
 K_{\mathfrak l}(q,z)
 =
 \PE\left[
 \frac{q}{1-q}\chi_{\mathfrak l}(z)
 \right].
\end{equation}
In defining the Casimir of $\mathfrak l$ one has to include its Abelian part.
Similarly, $\chi_{\mathfrak l}$ includes the character of the center. The proposed
wavefunction \eqref{eq:integer-slope-Levi} gives back \eqref{eq:BN-wavefunction} for $\mathfrak l=\mathfrak h$.

\paragraph{Cyclic monodromy and character branching.}

If $b>1$, there is another ingredient in the wavefunction: the monodromy
which permutes the $b$ eigenspaces in each nonzero orbit. We fix the overall phase of the cyclic permutation by requiring its determinant to be one. Its eigenvalues are
\begin{equation}
 \widehat\omega_a
 =
 \exp\left[\frac{2\pi i}{b}
 \left(a-\frac{b-1}{2}\right)\right],
 \qquad a=0,\ldots,b-1.
 \label{eq:centered-cyclic-phase}
\end{equation}
By construction, $\prod_{a=0}^{b-1}\widehat\omega_a=1$. We let \(S\) cyclically permute the eigenspaces in each black packet while leaving the blue block unchanged.

Denote the blue and black flavor alphabets by $X=(X_1,\ldots,X_r)$ and $U_i=(U_{i1},\ldots,U_{im_i})$ respectively.
For the flavor insertion $g$, we take $X$ on the blue block and $b$
copies of $U_i^{1/b}$ on the $i$-th black orbit. One then finds the following
eigenvalues of $Sg$:
\begin{equation}
 X_j,\qquad
 \widehat\omega_a U_{ij}^{1/b},
 \qquad
 1\leq j\leq m_i,\quad 0\leq a<b.
\end{equation}

We will label the polynomial representations of $GL(n)$ by partitions. For a
partition $w=(w_1,\ldots,w_n)$, our normalization of the quadratic Casimir is
\begin{equation}
 C_n(w)
 =
 \frac12(w,w+2\rho).
 \label{eq:GL-Casimir}
\end{equation}
Let $\widehat C_n$ denote the corresponding Casimir operator. On the cover, one has
a Casimir for each Levi block, and their sum is
\begin{equation}
 \widehat C_{\rm cov}
 =
 \widehat C_r+
 \sum_{i=1}^s\sum_{a=0}^{b-1}
 \widehat C_{m_i}^{(a)},
 \label{eq:covering-Casimir}
\end{equation}
where we omit the blue contribution for $r=0$.

The conjecture for the integer slope can now be generalized by inserting
the cyclic permutation into the trace:
\begin{equation}
 \frac{\Psi_\lambda^{\rm irr}}{K_{\rm irr}}
 =
 \operatorname{Tr}_{V_\lambda}
 \left[
 Sg\,q^{\frac{P}{b}
 (\widehat C_N-\widehat C_{\rm cov})}
 \right],
 \qquad P=b+k.
 \label{eq:equivariant-Levi-trace}
\end{equation}
Here $V_\lambda$ is the polynomial representation of $GL(N)$ specified by $\lambda$, where
$\lambda_N=0$. At the end we restrict the flavor variables to the determinant-one
torus.

Let us explain how to compute this trace. On restricting $V_\lambda$ to the Levi
on the cover, one has a blue representation and $b$ black
representations for each orbit. The permutation acts on the latter
labels, so a nonzero contribution to the trace is possible only when the
labels on the $b$ blocks of each orbit are equal.

The relevant character identity for a cyclic permutation $S_b$ acting on
tensor powers of a representation $W$ of $GL(m_i)$ is
\begin{equation}
 \operatorname{Tr}_{W^{\otimes b}}
 \left(S_b g_i^{\otimes b}\right)
 =
 \operatorname{Tr}_{W}(g_i^b).
 \label{eq:cyclic-trace-A}
\end{equation}

Evaluating the character of $V_\lambda$ on the eigenvalues of $Sg$, one can thus
write
\begin{equation}
 s_\lambda\left(
 X,\{\widehat\omega_a U_{ij}^{1/b}\}_{i,j,a}
 \right)
 =
 \sum_{\alpha,\boldsymbol\nu}
 D^\lambda_{\alpha,\boldsymbol\nu}
 s_\alpha(X)\prod_i s_{\nu_i}(U_i),
 \label{eq:branch}
\end{equation}
We use $s_w$ for the Schur polynomial of a partition $w$, with $\alpha$ a
representation label for $GL(r)$ and $\nu_i$ a representation label for $GL(m_i)$.
Collectively we denote the black labels by $\boldsymbol\nu=(\nu_1,\ldots,\nu_s)$.

 The homogeneity of the Schur polynomials implies
\begin{equation}
 |\lambda|
 =
 |\alpha|+b\sum_i|\nu_i|
 \label{eq:cyclic-charge-A}
\end{equation}
for any nonzero coefficient, with $|w|$ the size of the partition.

For any such channel, the Casimir of the covering Levi is
\begin{equation}
 C_r(\alpha)+b\sum_i C_{m_i}(\nu_i).
\end{equation}
The exponent assigned to this channel is therefore
\begin{equation}
 E(\lambda;\alpha,\boldsymbol\nu)
 =
 \frac{P}{b}
 \left[
 C_N(\lambda)-C_r(\alpha)
 -b\sum_i C_{m_i}(\nu_i)
 \right].
 \label{eq:energy}
\end{equation}
 The
contribution of a channel to the trace is
\begin{equation}
 D^\lambda_{\alpha,\boldsymbol\nu}
 q^{E(\lambda;\alpha,\boldsymbol\nu)}
 s_\alpha(X)\prod_i s_{\nu_i}(U_i).
\end{equation}

\paragraph{General residue partitions.}

It remains to specify how the wavefunction depends on the Nahm
partitions $f_B\vdash r$ and $f_i\vdash m_i$ of the blue and black punctures. For the
embedding $\iota_f$ of $\mathfrak{sl}_2$ associated with a partition $f$, we use the
following grading element:
\begin{equation}
 H_f=
 \iota_f\left(
 \frac12
 \begin{pmatrix}
 1&0\\
 0&-1
 \end{pmatrix}
 \right).
\end{equation}
Let $u$ and $c_i$ be the local flavor fugacities. We also introduce the
relative Abelian fugacities $v_0,v_i$, subject to
\begin{equation}
 v_0^r\prod_i v_i^{bm_i}=1.
 \label{eq:center-fugacities-A}
\end{equation}
The alphabets appropriate to the partially closed punctures are then
\begin{equation}
 X=v_0u q^{H_B},
 \qquad
 U_i=v_i^b c_iq^{H_i}.
 \label{eq:colored-specialization-A}
\end{equation}

The prefactor independent of the representation label is given by
\begin{equation}
 K_{\rm irr}
 =
 \PE\left[
 \frac{d_{\rm ab}q}{1-q}
 \right]
 K_{f_B}(q,u)\prod_i K_{f_i}(q,c_i),
 \qquad
 d_{\rm ab}=s-1+\mathbf 1_{r>0}.
 \label{eq:Kirr-A}
\end{equation}
Here $d_{\rm ab}$ is the number of relative Abelian factors. The factors $K_{f_B}$ and
$K_{f_i}$ are those of regular punctures, given in \eqref{eq:regular}.

\paragraph{Schur wavefunction and index.}

Putting these results together, we make the following conjecture for the
wavefunction of a type $A_{N-1}$ irregular puncture with Levi algebra \eqref{eq:covering-levi-A}:
\begin{equation}
 \Psi_\lambda(q)
 =
 K_{\rm irr}
 \sum_{\alpha,\boldsymbol\nu}
 D^\lambda_{\alpha,\boldsymbol\nu}
 q^{E(\lambda;\alpha,\boldsymbol\nu)}
 s_\alpha(X)\prod_i s_{\nu_i}(U_i).
 \label{eq:main}
\end{equation}
If there is also a regular puncture $f_R$ (the red puncture), the index of
the 4d theory is
\begin{equation}
 \mathcal I(q)
 =
 K_{f_R}(q,a)
 \sum_{\lambda\in P_+(A_{N-1})}
 \chi_\lambda(aq^{H_R})\Psi_\lambda(q).
 \label{eq:general-index-A}
\end{equation}

\subsection{Coulomb spectrum from the spectral curve}
\label{sec:CB}

We now turn to the computation of the Coulomb branch spectrum. The input
is again the colored partitions and the leading curve \eqref{eq:curve}. Write the
deformed curve as
\begin{equation}
 F(x,z)=F_0(x,z)+
 \sum_{d=2}^N\sum_j u_{d,j}x^{N-d}z^j.
\end{equation}
The scaling dimensions, with $P=b+k$, are given by
\begin{equation}
 [z]=\frac{b}{P},\qquad
 [x]=\frac{k}{P},\qquad
 \Delta(u_{d,j})=\frac{dk-bj}{P}.
 \label{eq:CB-dimension}
\end{equation}
A deformation gives a Coulomb branch operator only if $\Delta(u_{d,j})>1$.

Recall that the pole structure of a regular puncture is fixed by its
Nahm partition $f$. Denote by $p_d(f)$ the pole order of the degree-$d$
differential. For example, $p_d([1^n])=d-1$ and $p_d([n])=0$.

\paragraph{Red puncture.}

We put the red puncture $f_R$ at $z=0$. The pole structure of the red puncture at $z=0$ requires
$j\geq-p_d(f_R)$. On the other hand, the coefficient
$u_{d,j}$ of the monomial $x^{N-d}z^j$ has scaling dimension
\[
 \Delta(u_{d,j})=\frac{dk-bj}{b+k}.
\]
Requiring $\Delta(u_{d,j})>1$,
we obtain
\begin{equation}
 -p_d(f_R)\leq j\leq
 \left\lceil\frac{(d-1)k}{b}\right\rceil-2,
 \qquad 2\leq d\leq N.
 \label{eq:redbound}
\end{equation}

\paragraph{Blue puncture.}

Consider first the blue block of size $r$. Near the blue
block, the complementary factor has leading behavior
$z^{(N-r)k/b}$. Dividing the monomial $x^{N-d}z^j$
by this factor gives
\[
 x^{r-l}z^{j-(N-r)k/b},
 \qquad l=d-N+r.
\]
For $l>0$, this contributes to the degree-$l$ differential
of the blue block. In the local coordinate $w=1/z$, we have
\[
 z^{j-(N-r)k/b}(dz)^l
 =
 (-1)^l w^{-j+(N-r)k/b-2l}(dw)^l.
\]
The pole order of this differential must not exceed
$p_l(f_B)$, which requires
\[
 j-\frac{(N-r)k}{b}+2l\leq p_l(f_B).
\]
We thus obtain the bound
\begin{equation}
 j\leq \frac{(N-r)k}{b}+p_l(f_B)-2l,
 \qquad l=d-N+r>0.
 \label{eq:blue}
\end{equation}
Using $\Delta(u_{d,j})=(dk-bj)/P$, this can equivalently
be written as
\begin{equation}
 \Delta(u_{d,j})\geq
 l+\frac{b(l-p_l(f_B))}{P}.
\end{equation}
We discard the monomials which do not satisfy this bound.
For $d\leq N-r$, we have $l\leq0$, so the monomial does
not contribute to a positive-degree differential of the
blue block and no blue constraint is imposed.

\paragraph{Black punctures.}

For a black puncture of size $m_i$, we work on the
$b$-fold cover
\[
 t=z^{-1/b},\qquad X=t^{-b-1}x,
\]
so that the Seiberg--Witten differential becomes
$\lambda_{\rm SW}=-bXdt$. On the cover, each black
packet splits into $b$ blocks of size $m_i$, and the
Nahm partition $f_i$ specifies the pole structure
of each block.

The monomial $x^{N-d}z^j$ in the original curve
becomes
\[
 X^{N-d}t^{-(b+1)d-bj}
\]
after normalizing the curve to be monic in $X$.
We expand around the sheet $X=a_i t^{-P-1}$ by setting
$\widetilde X=X-a_i t^{-P-1}$. This gives
\[
 \sum_{s=0}^{N-d}
 \binom{N-d}{s}a_i^{N-d-s}
 t^{-(b+1)d-bj-(P+1)(N-d-s)}
 \widetilde X^s.
\]
The complementary factor has leading behavior
$t^{-(P+1)(N-m_i)}$. After dividing out this factor,
the coefficient of $\widetilde X^{m_i-l}$ contributes
to the degree-$l$ differential with the $t$ dependence
\[
 t^{dk-bj-l(P+1)}(dt)^l
 =
 t^{P(\Delta-l)-l}(dt)^l.
\]
Requiring its pole order to be no greater than
$p_l(f_i)$ gives
\[
 P(\Delta-l)-l\geq-p_l(f_i),
\]
or equivalently
\begin{equation}
 \Delta\geq l+\frac{l-p_l(f_i)}{P},
 \qquad 1\leq l\leq m_i.
 \label{eq:black}
\end{equation}

Denote by $D_\Delta$ the monomials of dimension $\Delta$
left after imposing the red and blue conditions.
For each $l$ that violates \eqref{eq:black}, the
corresponding Taylor coefficient must vanish, giving
\begin{equation}
 \sum_{\substack{(d,j)\in D_\Delta\\
                  N-d\geq m_i-l}}
 \binom{N-d}{m_i-l}
 a_i^{N-d-m_i+l}u_{d,j}=0.
 \label{eq:taylor}
\end{equation}
This gives a linear relation among the Coulomb branch operators of scaling dimension \(\Delta\).

\paragraph{Coulomb spectrum.}

We see that the effect of the blue puncture is to discard monomials,
while the effect of the black punctures is to impose relations within a
given scaling degree. Let
\begin{equation}
 t_i(\Delta)=
 \#\left\{
 1\leq l\leq m_i:
 \Delta<l+\frac{l-p_l(f_i)}{P}
 \right\}
\end{equation}
be the number of conditions at the $i$-th black puncture. Counting the
remaining modes gives the following multiplicity of operators of
dimension $\Delta$:
\begin{equation}
 n(\Delta)=
 \max\left\{0,\,
 |D_\Delta|-\sum_i t_i(\Delta)
 \right\},
 \qquad \Delta>1.
 \label{eq:CB}
\end{equation}

The resulting spectrum and rank of the Coulomb branch are
\begin{equation}
 \operatorname{Spec}_{\rm CB}
 =
 \bigcup_{\Delta>1}\{\Delta^{\,n(\Delta)}\},
 \qquad
 r_{\rm CB}=\sum_{\Delta>1}n(\Delta).
\end{equation}

\section{Consistency checks of the irregular wavefunction}
\label{sec:checks}

There are several ways to test the conjecture. For regular semisimple
irregular punctures, both the Schur index and its asymptotic growth
are known in many cases. To test our proposal in more general examples, we compute the central charges \(a,c\) and the Coulomb branch spectrum to identify the corresponding 4d theories. We then compare the unflavored Schur indices obtained from our wavefunctions with the known results. We also show how conformal gauging is realized at the level of our wavefunctions and derive general formulas for the central charges \(c\) of AD theories.

\subsection{Regular semisimple irregular punctures}
\label{subsec:recovery-known-schur}
\label{sec:cyclic-levi-voa}\label{sec:anomaly}

\paragraph{Asymptotic growth.}

Let us first compute the asymptotic behavior of the Schur index as the
fugacity approaches one. 

For the Levi \eqref{eq:covering-levi-A}, denote the cyclic permutation operator by $s$ and the flavor
insertion by $g$. Recall our formula for the wavefunction:
\begin{equation}
 \frac{\Psi_\lambda^{\rm irr}}{K_{\rm irr}}
 =\operatorname{Tr}_{V_\lambda}\left[
 sg q^{\frac{P}{b}(\widehat C_{\mathfrak g}
 -\widehat C_{\mathfrak l_{\rm cov}})}\right].
 \label{eq:voa-equivariant-relative-trace}
\end{equation}
The relative Casimir agrees with the difference of the $GL(n)$ Casimirs used
in \eqref{eq:energy}. In the case of full punctures, set the flavor fugacities to
one and write $\mathcal I(q)=K_{\rm total}(q)S(q)$ with $K_{\rm total}=K_{f_R}K_{\rm irr}$, and
\begin{equation}
 S(q)=\sum_\lambda\dim V_\lambda\,
 \operatorname{Tr}_{V_\lambda}\left[
 s q^{\frac{P}{b}(\widehat C_{\mathfrak g}
 -\widehat C_{\mathfrak l_{\rm cov}})}\right].
\end{equation}
Here the sum is over $\lambda$ with $\lambda_N=0$. The full regular puncture contributes
$\dim V_\lambda$ when its flavor fugacities are set to one.

We use the following definition of the growth function:
\begin{equation}
 \mathcal G=\lim_{\beta\to0^+}\frac{6\beta}{\pi^2}
 \log\mathcal I(e^{-\beta}).
 \label{eq:voa-growth-def}
\end{equation}
Since
\[
 \log\prod_{n=1}^{\infty}(1-e^{-n\beta})^{-1}
 \sim\frac{\pi^2}{6\beta},
\]
one finds the following contribution from the $K$-factors:
\begin{equation}
 \mathcal G_K=\dim\mathfrak g+\dim\mathfrak g_B
 +\sum_i\dim\mathfrak g_{K,i}+d_{\rm ab}
 =N^2+r^2+\sum_i m_i^2-2,
\end{equation}
Here $\mathfrak g_B=\mathfrak{sl}_r$ and $\mathfrak g_{K,i}=\mathfrak{sl}_{m_i}$ are the semisimple flavor algebras of the full blue and
black punctures respectively. 

To compute the other contribution, it is useful to view
$S(q)$ as a heat kernel. Take $G_c=SU(N)$ with the
bi-invariant metric given by
$\langle X,Y\rangle=-\operatorname{Tr}(XY)$.
There is an orthogonal decomposition
\[
 \mathfrak g_c=\mathfrak l_c\oplus\mathfrak m,
\]
where $\mathfrak l_c$ is the compact real form of the
Levi on the cover. The horizontal Laplacian is minus
the relative Casimir:
\begin{equation}
 \mathcal L_{\mathfrak m}
 =\frac12\sum_a X_a^2,
\end{equation}
where $X_a$ are the left-invariant vector fields
associated with an orthonormal basis of $\mathfrak m$.

Let $p_t^{\mathfrak m}(g)$ denote the heat kernel
associated with $\mathcal L_{\mathfrak m}$, defined by
\begin{equation}
 \frac{\partial}{\partial t}p_t^{\mathfrak m}(g)
 =\mathcal L_{\mathfrak m}p_t^{\mathfrak m}(g),
 \qquad
 \lim_{t\to0^+}p_t^{\mathfrak m}(g)=\delta_1(g).
\end{equation}
For a proper Levi of a simple
Lie algebra, the Lie brackets of the horizontal vector
fields generate $\mathfrak g_c$. Thus the operator
satisfies Hörmander's condition and admits a smooth
heat kernel for $t>0$.

The Peter--Weyl expansion of this heat kernel is
\begin{equation}
 p_t^{\mathfrak m}(g)
 =
 \sum_{\lambda\in P_+(A_{N-1})}
 \dim V_\lambda\,
 \operatorname{Tr}_{V_\lambda}
 \left[
 \rho_\lambda(g^{-1})
 e^{-t(\widehat C_{\mathfrak g}
       -\widehat C_{\mathfrak l_c})}
 \right],
\end{equation}
where the relative Casimir acts on $V_\lambda$.
Consequently, we obtain
\begin{equation}
 S(e^{-\beta})
 =
 p_{\beta P/b}^{\mathfrak m}(s^{-1}).
\end{equation}

Using the small-time asymptotics of a sub-Riemannian
heat kernel \cite{barilari2012small}, and taking into
account the factor $1/2$ in our definition of the
Laplacian, we find
\begin{equation}
 \log S(e^{-\beta})
 =
 -\frac{b}{2\beta P}
 d_{\rm SR}(1,s)^2+o(\beta^{-1}),
 \qquad
 \mathcal G_S
 =
 -\frac{3b}{\pi^2P}d_{\rm SR}(1,s)^2.
\end{equation}
Here $d_{\rm SR}$ is the sub-Riemannian distance
obtained by restricting paths to the horizontal
distribution $\mathfrak m$.

Recall that the eigenangles of the permutation operator on a black orbit are
\begin{equation}
 \theta_a=\frac{2\pi}{b}\left(a-\frac{b-1}{2}\right),
 \qquad a=0,\ldots,b-1.
\end{equation}
To compute the sub-Riemannian distance, consider one black
packet of multiplicity $m_i$. Label its $b$ copies by
$a=0,\ldots,b-1$, and define the Fourier matrix
\[
 F_{pa}=\frac{1}{\sqrt b}\omega_b^{pa},
 \qquad
 \omega_b=e^{2\pi i/b}.
\]
The eigenangles of the determinant-one cyclic permutation are
\[
 \theta_a=\frac{2\pi}{b}
 \left(a-\frac{b-1}{2}\right),
 \qquad
 \sum_{a=0}^{b-1}\theta_a=0.
\]
In the covering basis, its logarithm is
\[
 A_i=
 \left(F\,\operatorname{diag}(i\theta_0,\ldots,
 i\theta_{b-1})F^\dagger\right)
 \otimes\mathbf 1_{m_i}.
\]
More explicitly, its $(p,q)$ block is
\[
 (A_i)_{pq}
 =\frac{i}{b}\sum_{a=0}^{b-1}
 \theta_a\omega_b^{a(p-q)}\mathbf 1_{m_i}.
\]
In particular,
\[
 (A_i)_{pp}
 =\frac{i}{b}\sum_{a=0}^{b-1}\theta_a
 \mathbf 1_{m_i}=0.
\]
Thus $A_i$ has only off-diagonal blocks and belongs to
$\mathfrak m$. Since the logarithm vanishes on the blue
block, the full logarithm $A=\log s$ is horizontal.

The path
\[
 \gamma(\tau)=e^{\tau A},\qquad 0\leq\tau\leq1,
\]
is therefore horizontal and connects $1$ to $s$.
Moreover,
\[
 \max_a|\theta_a|
 =\frac{\pi(b-1)}{b}<\pi,
\]
so $\gamma$ is a
shortest geodesic for the bi-invariant metric. It is
therefore also a shortest horizontal path.

Its length follows from
\[
\begin{aligned}
 d_{\rm SR}(1,s)^2
 &=\sum_i m_i\sum_{a=0}^{b-1}\theta_a^2\\
 &=\frac{\pi^2(b^2-1)}{3b}\sum_i m_i.
\end{aligned}
\]

Adding the contributions from the prefactors and the heat kernel, we get
the following growth function when all the punctures are full:
\begin{equation}
 \mathcal G_{\rm full}
 =\dim\mathfrak g+\dim\mathfrak g_B
 +\sum_i\dim\mathfrak g_{K,i}+d_{\rm ab}
 -\frac{(b^2-1)\sum_i m_i}{P}.
 \label{eq:voa-growth-full}
\end{equation}

Let us specialize to regular semisimple irregular punctures, i.e.
$m_i=1$ and $r=0$ or $1$. Write $N=Mb+r$, with $M$ the number of black packets.
There are $f_0=M+r-1$ independent irregular mass parameters. For $b>1$ one has
$M=\lfloor N/b\rfloor$. From \eqref{eq:voa-growth-full} we get
\begin{equation}
 \mathcal G_{\rm full}=\dim\mathfrak g+f_0
 -\frac{d(b)}{P},\qquad
 d(b)=\left\lfloor\frac Nb\right\rfloor(b^2-1).
 \label{eq:voa-rs-growth-full}
\end{equation}
The function $d(b)$ agrees with the one found in \cite{Li:2022njl}; in particular, $d(N)=N^2-1$
and $d(N-1)=N(N-2)$.

Consider also the closure of the red puncture to the orbit $\mathcal O_f$. Suppose
it is a nilpotent Higgsing and that there are no extra IR sectors other
than the $\frac12\dim\mathcal O_f$ Goldstone hypermultiplets. Each hypermultiplet has $48(c-a)=2$.
Subtracting their contribution gives $\mathcal G_f=\mathcal G_{\rm full}-\dim\mathcal O_f$, i.e.
\begin{equation}
 \mathcal G_f=\operatorname{rank}\mathfrak g+f_0
 -\frac{d(b)}{P}+\dim\mathcal O_{\rm prin}-\dim\mathcal O_f.
 \label{eq:voa-growth-general}
\end{equation}
This is precisely equation (2.21) of \cite{Li:2022njl}.  In the boundary admissible case one can also
use the specialized index directly, as we discuss next.

\paragraph{Boundary admissible levels.}

Let us take
\[
    \mathfrak g=\mathfrak{sl}_N,\qquad
    b=N,\qquad \gcd(N,P)=1.
\]
In this case there is just one simple black puncture and no blue
puncture. There are no irregular mass parameters, and the Levi on the
cover is the Cartan algebra.

The $s$ permutes the $N$ eigenlines. Its action on the
weights only fixes the zero weight.
Thus the trace can be taken over the zero-weight subspace, on which the
Cartan Casimir is zero. We find
\begin{align}
    \Psi_\lambda^{\rm irr}(q)
    &=
    \operatorname{Tr}_{V_\lambda}
    \left[
    s q^{\frac PN
    (\widehat C_{\mathfrak g}-\widehat C_{\mathfrak h})}
    \right]\\
    &=
    q^{\frac PN C_{\mathfrak g}(\lambda)}
    \operatorname{Tr}_{V_\lambda[0]}(s)\\
    &=
    q^{\frac PN C_{\mathfrak g}(\lambda)}
    \chi_\lambda(s).
    \label{eq:boundary-irregular-wavefunction}
\end{align}

Recall that $s$ is conjugate to the principal element
\[
    \exp\left(\frac{2\pi i\rho^\vee}{N}\right).
\]
Using the Weyl character formula, one has
\[
    \chi_\lambda(s)=
    \begin{cases}
    \epsilon(w),&
    \lambda+\rho=w(\rho)+N\gamma,\quad
    \gamma\in Q^\vee,\\
    0,&\text{otherwise}.
    \end{cases}
\]
Here $Q^\vee$ denotes the coroot lattice and $w$ belongs to the finite Weyl
group.

We now use the Kostant--Fegan character expansion of
the Macdonald denominator \cite{Lu:2025ecb}
\begin{equation}
    \sum_{\lambda\in P_+}
    Q^{C_{\mathfrak g}(\lambda)/N}
    \chi_\lambda(s)\chi_\lambda(z)
    =
    \operatorname{PE}\left[
    -\frac{Q}{1-Q}\chi_{\rm adj}(z)
    \right].
    \label{eq:boundary-denominator-identity}
\end{equation}
Setting $Q=q^P$ in the identity gives
\begin{equation}
    \sum_\lambda
    \Psi_\lambda^{\rm irr}(q)\chi_\lambda(z)
    =
    \operatorname{PE}\left[
    -\frac{q^P}{1-q^P}\chi_{\rm adj}(z)
    \right].
\end{equation}

In the presence of a full red puncture, the remaining factor in the
index is
\[
    K_{\rm full}(q,z)
    =
    \operatorname{PE}\left[
    \frac q{1-q}\chi_{\rm adj}(z)
    \right]
\]
so that the index becomes
\begin{equation}
    \mathcal I(q,z)=
    \operatorname{PE}\left[
    \frac{q-q^P}{(1-q)(1-q^P)}
    \chi_{\rm adj}(z)
    \right].
    \label{eq:recovered-boundary-full}
\end{equation}
The right-hand side is the vacuum character of the affine VOA with
boundary admissible level
\[
    \widetilde k=-N+\frac NP.
\]
This agrees with the result derived in \cite{Song:2017oew}.
\paragraph{Comparison with exact non-Lagrangian indices.}

We can make another check in the cases where the indices of type-I
theories $D_p(\mathfrak{sl}_N,[Y])$ \cite{Beem:2023ofp,Pan:2025vyu}. Let us first
consider four of their examples.

It is convenient to introduce the integers
\[
 M=\gcd(N,p),\qquad
 b=\frac NM,\qquad
 P=\frac pM,\qquad k=P-b.
\]
In the colored description, $r=0$ and there are $M$ simple black
punctures.

We compare our normalized flavored Schur indices with the exact
indices obtained from the $SU(2)$ gauging descriptions in
\cite{Pan:2025vyu}, using the flavor fugacities $b_1,b_2$ of that
reference. For convenience, we introduce the notation
\begin{equation}
    U_n=u^n+u^{-n},\qquad V_n=v^n+v^{-n},
\end{equation}
where $u$ and $v$ are specified for each example below.

For $D_6(\mathfrak{sl}_4,[2,2])$, with $(b,P)=(2,3)$, we set
$u=b_1^4$ and $v=b_1^4b_2^2$. Our wavefunction gives
\begin{align}
    \mathcal I_{D_6(\mathfrak{sl}_4,[2,2])}
    &=1+(2+V_1)q
    +(8+U_1+4V_1+V_2)q^2
    \notag\\
    &\quad +(22+4U_1+14V_1+4V_2+V_3
    +2U_1V_1)q^3
    \notag\\
    &\quad +\bigl(
    63+15U_1+U_2+42V_1+17V_2+4V_3+V_4
    \notag\\
    &\hspace{2.5cm}
    +8U_1V_1+2U_1V_2
    \bigr)q^4+O(q^5).
\end{align}
In particular, the coefficient of $q$ is
$1+\chi_{\mathrm{adj}}^{SU(2)}(b_1^2b_2)$,
in agreement with the flavor symmetry algebra
$\mathfrak{su}(2)\oplus\mathfrak{u}(1)$.

For $D_6(\mathfrak{sl}_4,[3,1])$, with $(b,P)=(2,3)$,
we set $u=b_1$ and $v=b_2$. The expansion is
\begin{align}
    \mathcal I_{D_6(\mathfrak{sl}_4,[3,1])}
    &=1+2q+(6+V_2+U_1V_1)q^2
    \notag\\
    &\quad +(14+3V_2+3U_1V_1)q^3
    \notag\\
    &\quad +\bigl(
    32+U_2+9V_2+V_4+9U_1V_1
    +U_1V_3+U_2V_2
    \bigr)q^4
    \notag\\
    &\quad +\bigl(
    66+4U_2+22V_2+3V_4+22U_1V_1
    \notag\\
    &\hspace{2.5cm}
    +4U_1V_3+3U_2V_2
    \bigr)q^5+O(q^6).
\end{align}

For $D_{10}(\mathfrak{sl}_4,[4])$, with $(b,P)=(2,5)$,
we set $u=b_1^6$. We obtain
\begin{align}
    \mathcal I_{D_{10}(\mathfrak{sl}_4,[4])}
    &=1+q+3q^2+(6+U_1)q^3
    +(13+2U_1)q^4
    \notag\\
    &\quad +(23+6U_1)q^5
    +(45+12U_1+U_2)q^6
    \notag\\
    &\quad +(77+25U_1+2U_2)q^7+O(q^8).
\end{align}

These expansions agree with the corresponding flavored Schur
indices obtained in \cite{Pan:2025vyu} through orders $q^4$,
$q^5$, and $q^7$, respectively.  
\subsection{A local formula for the central charges}
\label{subsec:central-charge-from-CB}

A useful consequence of the wavefunction concerns the flavor levels and
conformal central charges. We will see that the central charge of the
Schur VOA can be written as a sum of terms associated with individual
punctures, provided a condition on the Coulomb branch spectrum is
satisfied. This follows by comparing the Coulomb branch dimensions and
the growth of the index with the corresponding central charges from
quantum Hamiltonian reduction. 

\paragraph{Flavor levels.}

We use the shifted level $u=\kappa+h^\vee$, with $\kappa$ the affine level and $h^\vee$ the dual
Coxeter number. Recall that the Sugawara conformal weight of an affine
highest-weight state labeled by $\lambda$ is
\begin{equation}
    h_\lambda^{\mathrm{Sug}}
    =
    \frac{(\lambda,\lambda+2\rho)}{2u}
    =
    \frac{C(\lambda)}{u}.
\end{equation}
The part of the exponent \eqref{eq:energy} coming from the semisimple algebras is
\begin{equation}
    \frac{P}{b}C_{\mathfrak{sl}_N}(\lambda)
    -
    \frac{P}{b}C_{\mathfrak{sl}_r}(\alpha)
    -
    P\sum_i C_{\mathfrak{sl}_{m_i}}(\beta_i).
\end{equation}
Note the factor from the $b$ identical copies of the Casimir on each
black orbit. Comparing with the Sugawara weights, we would assign the
following shifted levels to the three kinds of full punctures:
\begin{equation}
    u_R=\frac{b}{P},\qquad
    u_B=-\frac{b}{P},\qquad
    u_{K,i}=-\frac{1}{P}.
    \label{eq:cc-shifted-levels}
\end{equation}
The
predicted levels of the full punctures are then
\begin{equation}
    k_R=N-\frac{b}{P},\qquad
    k_B=r+\frac{b}{P},\qquad
    k_{K,i}=m_i+\frac{1}{P}.
    \label{eq:colored-flavor-levels}
\end{equation}

Let $u=k+h^\vee$ be the shifted affine level. For
$A,B\in\mathfrak a^\natural$, where $\mathfrak a^\natural$
is the centralizer of the Nahm embedding, the quantum
Drinfeld--Sokolov reduction induces the following
bilinear form on the residual affine algebra \cite{kac2003quantum}:
\begin{equation}
\begin{aligned}
\kappa^\natural(A,B)
={}&u(A,B)_{\mathfrak a}-\frac12\operatorname{Tr}_{\mathfrak a_0}
  (\operatorname{ad}A\,\operatorname{ad}B)-\frac12\operatorname{Tr}_{\mathfrak a_{1/2}}
  (\operatorname{ad}A\,\operatorname{ad}B),
\end{aligned}
\label{eq:DS-level}
\end{equation}
where $\mathfrak a_\ell$ denotes the grade-$\ell$
subspace with respect to the Nahm grading.

To determine the residual flavor levels, consider a Nahm
partition $f=[1^{n_1}2^{n_2}\cdots]$ of $n$. Under the
associated $\mathfrak{sl}_2$ embedding,
\begin{equation}
 \mathbb C^n=\bigoplus_d V_d\otimes W_d,
 \qquad \dim V_d=d,\qquad \dim W_d=n_d,
\end{equation}
where $V_d$ is the $d$-dimensional irreducible
$\mathfrak{sl}_2$ representation. The residual symmetry
is $\mathfrak s(\bigoplus_d\mathfrak{gl}(W_d))$.

Consider a factor $\mathfrak{sl}(W_d)$, with $n_d\geq2$.
Its embedding index in $\mathfrak{sl}_n$ is $d$, since
\begin{equation}
 \operatorname{Tr}_{\mathbb C^n}(AB)
 =d\,\operatorname{Tr}_{W_d}(AB).
\end{equation}
Thus the first term in the DS level formula contributes
$d u\,\operatorname{Tr}_{W_d}(AB)$.

The DS correction involves the grades zero and $1/2$.
Using
\begin{equation}
 \operatorname{End}(\mathbb C^n)
 =
 \bigoplus_{d,e}
 (V_d^*\otimes V_e)\otimes
 \operatorname{Hom}(W_d,W_e),
\end{equation}
together with the Clebsch--Gordan decomposition
\begin{equation}
 V_d^*\otimes V_e
 =
 \bigoplus_{j=1}^{\min(d,e)}
 V_{d+e-2j+1},
\end{equation}
each summand contributes one state to
$\mathfrak a_0\oplus\mathfrak a_{1/2}$.
Combining the contributions from
$\operatorname{Hom}(W_d,W_e)$ and
$\operatorname{Hom}(W_e,W_d)$ gives
\begin{equation}
 \operatorname{Tr}_{\mathfrak a_0\oplus\mathfrak a_{1/2}}
 (\operatorname{ad}A\operatorname{ad}B)
 =
 2\sum_e n_e\min(d,e)\,
 \operatorname{Tr}_{W_d}(AB).
\end{equation}
Substituting into the DS level formula, we obtain
\begin{equation}
 \kappa_{f,d}
 =
 du-\sum_e n_e\min(d,e).
\end{equation}
In the four-dimensional convention, the corresponding
flavor level is therefore
\begin{equation}
k_{f,d}
 =\sum_e n_e\min(d,e)-du
 =\sum_{j=1}^d f_j^T-du,
 \label{eq:general-colored-flavor-levels}
\end{equation}
where $f_j^T=\sum_{e\geq j}n_e$.

\paragraph{Anomaly relations.}

Let $\operatorname{Spec}_{\mathrm{CB}}$ be the Coulomb branch spectrum. We
will need the following weighted sum of the dimensions:
\begin{equation}
    S=
    \sum_{\Delta\in\operatorname{Spec}_{\mathrm{CB}}}
    (2\Delta-1).
    \label{eq:cc-weighted-spectrum}
\end{equation}
We assume the Shapere--Tachikawa formula \cite{Shapere:2008zf} and the Cardy formula for the
Schur index, which in our notation read
\begin{equation}
    2a-c=\frac{S}{4},
    \qquad
    c-a=\frac{\mathcal G}{48},
\end{equation}
with $\mathcal G$ the growth function defined in \eqref{eq:voa-growth-def}. Solving for the two central
charges gives
\begin{equation}
    a=\frac{S}{4}+\frac{\mathcal G}{48},
    \qquad
    c=\frac{S}{4}+\frac{\mathcal G}{24},
\end{equation}
Using the 4d/2d relation $c_{2d}=-12c$, one finds
\begin{equation}
    c_{2d}
    =
    -3S-\frac{\mathcal G}{2}.
    \label{eq:cc-ST-Cardy}
\end{equation}

\paragraph{Full punctures.}

Take all punctures to be full:
\begin{equation}
 f_R=[1^N],\qquad f_B=[1^r],\qquad
 f_i=[1^{m_i}],\qquad N=r+b\sum_i m_i.
\end{equation}
We first compute the Coulomb spectrum by subtracting
all local constraints with their multiplicities. At a full
puncture, $p_d=d-1$. The red, blue and black contributions
are respectively
\begin{align}
 \Delta_R&=d-\frac{b}{P}h,
 &2\leq d\leq N,\quad h\geq1,
 \notag\\
 \Delta_B&=l-\frac{b}{P}h,
 &2\leq l\leq r,\quad h\geq0,
 \notag\\
 \Delta_{K,i}&=l-\frac{h}{P},
 &2\leq l\leq m_i,\quad h\geq0.
 \label{eq:full-mode-dimensions}
\end{align}
These expressions follow directly from
\eqref{eq:redbound}--\eqref{eq:black}, using
$\Delta=(dk-bj)/P$ and $N-r=bM$, where
$M=\sum_i m_i$.

Restricting to $\Delta>1$, the weighted sum is
\begin{equation}
\begin{aligned}
 S_{\rm full}
 ={}& A_N(P,b)-A_r(P,b)-(r^2-1)\mathbf 1_{r>0}\\
 &-\sum_i\big[A_{m_i}(P,1)+m_i^2-1\big],
\end{aligned}
\label{eq:cc-full-A-sum}
\end{equation}
where
\begin{equation}
 A_n(P,b)=
 \sum_{d=2}^{n}
 \sum_{\substack{h\geq1\\d-bh/P>1}}
 \left(2d-1-\frac{2bh}{P}\right),
 \qquad A_0=A_1=0.
\end{equation}

To evaluate the red-minus-blue contribution, set $j=d-1$ and
\begin{equation}
 H_j=\left\lceil\frac{Pj}{b}\right\rceil-1
 =\frac{Pj}{b}-\epsilon_j,
 \qquad
 \epsilon_j=\frac{Pj}{b}
 -\left\lceil\frac{Pj}{b}\right\rceil+1.
\end{equation}
The sum at fixed $j$ is
\begin{equation}
 F_j=\frac{P}{b}j(j+1)-j-\epsilon_j
 +\frac{b}{P}\epsilon_j(1-\epsilon_j).
\end{equation}
Since $\gcd(P,b)=1$, the $\epsilon_j$ are periodic with period
$b$, and over one period
\begin{equation}
 \sum\epsilon_j=\frac{b+1}{2},
 \qquad
 \sum\epsilon_j(1-\epsilon_j)=\frac{b^2-1}{6b}.
\end{equation}
The interval $r\leq j\leq N-1$ contains $M$ full periods.
Summing gives
\begin{equation}
\begin{aligned}
 A_N(P,b)-A_r(P,b)
 ={}&\frac{P}{3b}\big[L(N)-L(r)\big]
 -\frac{N^2-r^2+M}{2}\\
 &+\frac{M(b^2-1)}{6P}+\delta_{r,0},
\end{aligned}
\label{eq:cc-red-blue-sum}
\end{equation}
where $L(n)=n(n^2-1)$. The last term corrects the
spurious $j=0$ contribution when $r=0$.

For a black puncture, there are no rounding corrections.
Direct summation gives
\begin{equation}
 A_m(P,1)+m^2-1
 =\sum_{j=1}^{m-1}\sum_{h=0}^{Pj-1}
 \left(2j+1-\frac{2h}{P}\right)
 =\frac{P}{3}L(m)+\frac{m(m-1)}{2}.
\end{equation}
Substituting into \eqref{eq:cc-full-A-sum}, we obtain
\begin{equation}
\begin{aligned}
 S_{\rm full}
 ={}&\frac{P}{3b}
 \left[L(N)-L(r)-b\sum_iL(m_i)\right]\\
 &-\frac12\left(N^2+r^2+\sum_i m_i^2-2\right)
 +\frac{b^2-1}{6P}\sum_i m_i.
\end{aligned}
\label{eq:cc-full-S}
\end{equation}

On the other hand, the heat-kernel calculation gives
\begin{equation}
 \mathcal G_{\rm full}
 =N^2+r^2+\sum_i m_i^2-2
 -\frac{b^2-1}{P}\sum_i m_i.
\label{eq:cc-full-growth}
\end{equation}
The first terms give the dimension of the flavor algebra
\begin{equation}
 \mathfrak{sl}_N\oplus\mathfrak{sl}_r
 \oplus\bigoplus_i\mathfrak{sl}_{m_i}
 \oplus\mathfrak u(1)^{d_{\rm ab}},
 \qquad
 d_{\rm ab}=s-1+\mathbf 1_{r>0},
\end{equation}
where $s$ is the number of black punctures. Combining
\eqref{eq:cc-full-S} and \eqref{eq:cc-full-growth}, the
terms proportional to $(b^2-1)\sum_i m_i$ cancel, yielding
\begin{equation}
\begin{aligned}
 -3S_{\rm full}
 -\frac{\mathcal G_{\rm full}}{2}
 ={}&N^2+r^2+\sum_i m_i^2-2\\
 &-\frac{P}{b}L(N)+\frac{P}{b}L(r)
 +P\sum_iL(m_i).
\end{aligned}
\end{equation}

Finally, recall that the Sugawara central charge of
$\widehat{\mathfrak{sl}}_n$ at shifted level
$u=\kappa+n$ is
\begin{equation}
 c_{\rm aff}(\mathfrak{sl}_n,\kappa)
 =n^2-1-\frac{L(n)}{u}.
\end{equation}
Using the shifted levels \eqref{eq:cc-shifted-levels},
we find
\begin{equation}
\begin{aligned}
 -3S_{\rm full}
 -\frac{\mathcal G_{\rm full}}{2}
 ={}&
 c_{\rm aff}(\mathfrak{sl}_N,\kappa_R)
 +c_{\rm aff}(\mathfrak{sl}_r,\kappa_B)\\
 &+\sum_i c_{\rm aff}(\mathfrak{sl}_{m_i},\kappa_{K,i})
 +d_{\rm ab}.
\end{aligned}
\label{eq:cc-full-anomaly}
\end{equation}
Thus the Virasoro central charge agrees with the
sum of the affine Sugawara central charges and the
Heisenberg contribution.

\paragraph{Partial closures and DS reduction.}

Consider closing a puncture associated with
$\mathfrak a=\mathfrak{sl}_n$ to a Nahm partition $f$.
It is convenient to define
\begin{equation}
 h_d=d-p_d(f),
\end{equation}
which is the row number of the $d$th box in $f^T$.
For a full puncture, $h_d=1$.

Relative to the full puncture, the stronger pole
conditions remove additional modes. For the red, blue
and black punctures, their scaling dimensions are
respectively
\begin{equation}
\begin{aligned}
 \Delta_R&=d-\frac{b}{P}j,
 &1\leq j<h_d,\\
 \Delta_B&=d+\frac{b}{P}j,
 &1\leq j<h_d,\\
 \Delta_{K,i}&=d+\frac{j}{P},
 &1\leq j<h_d.
\end{aligned}
\end{equation}
These three cases can be written uniformly as
\begin{equation}
 \Delta_{d,j}=d-uj,\qquad
 1\leq d\leq n,\quad 1\leq j<h_d,
 \label{eq:cc-deleted-degrees}
\end{equation}
where $u$ is the shifted level of the corresponding
puncture:
\[
 u_R=\frac bP,\qquad
 u_B=-\frac bP,\qquad
 u_{K,i}=-\frac1P.
\]
Counting all these subtractions, including those with
$\Delta_{d,j}\leq1$, gives
\begin{equation}
\begin{aligned}
 \delta S
 &=-\sum_{d=1}^n\sum_{j=1}^{h_d-1}
       (2d-1-2uj)\\
 &=-\sum_{d=1}^n
 \left[(h_d-1)(2d-1)-u h_d(h_d-1)\right].
\end{aligned}
\label{eq:cc-closure-S}
\end{equation}

For the growth function, we assume that the change in
$c-a$ under nilpotent Higgsing is accounted for by the
Goldstone hypermultiplets associated with the orbit
$\mathcal O_f$. Since their number is
$\frac12\dim_{\mathbb C}\mathcal O_f$, anomaly matching
gives
\begin{equation}
 \delta(c-a)=-\frac{\dim\mathcal O_f}{48},
 \qquad
 \delta\mathcal G=-\dim\mathcal O_f.
 \label{eq:cc-closure-growth}
\end{equation}
We make the same assumption for closures of the
irregular colored punctures. Combining
\eqref{eq:cc-closure-S} and \eqref{eq:cc-closure-growth}
with the Shapere--Tachikawa relation, we obtain
\begin{equation}
\begin{aligned}
 \delta c_{2d}
 ={}&
 3\sum_d\left[
 (h_d-1)(2d-1)-u h_d(h_d-1)
 \right]\\
 &+\frac12\dim\mathcal O_f.
\end{aligned}
\label{eq:cc-closure-shift}
\end{equation}

We now compare this result with quantum
Drinfeld--Sokolov reduction. Let $H$ be the dominant
half-Cartan element of the Nahm embedding, and denote
the corresponding grading by
\[
 \mathfrak a=\bigoplus_{\ell\in\frac12\mathbb Z}
 \mathfrak a_\ell,\qquad
 \mathfrak a_\ell=\{X\in\mathfrak a:[H,X]=\ell X\}.
\]
With roots normalized to have length squared two,
the following partition identities hold:
\begin{align}
 \sum_d h_d(h_d-1)
 &=4|H|^2,
 \label{eq:cc-partition-id1}\\
 \sum_d(h_d-1)(2d-1)
 &=8(\rho,H)
 -\frac12\left(
 \dim\mathfrak a-\dim\mathfrak a_0
 \right),
 \label{eq:cc-partition-id2}
\end{align}
where $\rho$ is the Weyl vector. 

Moreover, the centralizer of the nilpotent element has
dimension
\[
 \dim\mathfrak a^{f_{\mathrm{nil}}}
 =\dim\mathfrak a_0+\dim\mathfrak a_{1/2},
\]
so that
\begin{equation}
 \dim\mathcal O_f
 =\dim\mathfrak a-\dim\mathfrak a_0
 -\dim\mathfrak a_{1/2}.
\end{equation}
Substituting these identities into
\eqref{eq:cc-closure-shift}, we find
\begin{equation}
\begin{aligned}
 \delta c_{2d}
 ={}&
 \dim\mathfrak a_0-\dim\mathfrak a
 -\frac12\dim\mathfrak a_{1/2}\\
 &+24(\rho,H)-12u|H|^2.
\end{aligned}
\label{eq:cc-DS-virtual}
\end{equation}

On the VOA side, the central charges before and after
DS reduction are
\begin{align}
 c_{\mathrm{aff}}(\mathfrak a,\kappa)
 &=
 \dim\mathfrak a-\frac{12}{u}|\rho|^2,\\
 c_W(\mathfrak a,\kappa,f)
 &=
 \dim\mathfrak a_0
 -\frac12\dim\mathfrak a_{1/2}
 -\frac{12}{u}|\rho-uH|^2.
 \label{eq:cc-W-central-charge}
\end{align}
Expanding the square, we obtain
\begin{equation}
\begin{aligned}
 c_W(\mathfrak a,\kappa,f)
 -c_{\mathrm{aff}}(\mathfrak a,\kappa)
 ={}&
 \dim\mathfrak a_0-\dim\mathfrak a
 -\frac12\dim\mathfrak a_{1/2}\\
 &+24(\rho,H)-12u|H|^2.
\end{aligned}
\end{equation}
This precisely agrees with
\eqref{eq:cc-DS-virtual}. Thus the change in the
Virasoro central charge under puncture closure coincides
with the central charge shift under quantum DS reduction.

The
result is the following local formula for the central charge:
\begin{equation}
\begin{aligned}
    c_{2d}
    ={}&
    c_W(\mathfrak{sl}_N,\kappa_R,f_R)
    +c_W(\mathfrak{sl}_r,\kappa_B,f_B)\\
    &+\sum_i
    c_W(\mathfrak{sl}_{m_i},\kappa_{K,i},f_i)
    +d_{\mathrm{ab}}.
\end{aligned}
    \label{eq:cc-local-sum}
\end{equation}
The terms of absent blocks and trivial semisimple algebras are
understood to be zero.

Thus one can compute both conformal anomalies using just the colored
partitions and the slope. The growth function, including the closure
contributions, is
\begin{equation}
    \mathcal G
    =
    N^2+r^2+\sum_i m_i^2-2
    -\frac{b^2-1}{P}\sum_i m_i
    -\sum_f\dim\mathcal O_f,
\end{equation}
while the weighted sum is obtained from \eqref{eq:cc-full-S} and \eqref{eq:cc-closure-S}. One can then use
\eqref{eq:cc-ST-Cardy} to find the four-dimensional central charges.

The equality \eqref{eq:cc-local-sum} suggests an
interesting question about the VOA. Let
$\mathcal U$ denote the tensor product of the local
$W$-algebras and the relative Heisenberg algebra.
Can $\mathcal U$ be embedded into the Schur VOA
$\mathcal V_{\mathrm{Schur}}$ as a vertex subalgebra?
Matching central charges is necessary, but one must
also establish that the factors mutually commute and
that their Virasoro fields satisfy
\begin{equation}
 T_{\mathrm{Schur}}
 =
 T_R+T_B+\sum_i T_{K,i}+T_{\mathrm{ab}}.
\end{equation}

Even if such a conformal embedding exists, the full
Schur VOA need not coincide with $\mathcal U$.
It may be a nontrivial extension by additional
$\mathcal U$-modules:
\begin{equation}
 \mathcal V_{\mathrm{Schur}}
 =
 \bigoplus_{\alpha\in\mathcal E}
 \mathcal M_\alpha^{R}\otimes
 \mathcal M_\alpha^{B}\otimes
 \bigotimes_i\mathcal M_\alpha^{K_i}
 \otimes\mathcal F_\alpha,
\end{equation}
where the vacuum sector occurs once and the additional
sectors are combined through intertwining operators.
Such extensions do not change the central charge or
the Virasoro field, but are essential for reconstructing
the full VOA and its vacuum character.

\subsection{Equivariant Levi branching and TQFT gluing}
\label{sec:equivariant-gluing}

Another useful property of our formula is its behavior under further
restriction to a Levi subalgebra. We will use this property to relate a
theory with several black punctures to a theory obtained by gauging
smaller matter sectors.

For simplicity, start with type $A$ and one blue puncture of size $r$
and two black punctures of sizes $m_1$ and $m_2$. Put
\begin{equation}
    N=r+b(m_1+m_2),\qquad
    M=r+bm_2,
\end{equation}
so that $N=M+bm_1$. We take $M\geq2$. Consider the restriction
\begin{equation}
    GL(N)\supset
    GL(r)\times GL(m_1)^b\times GL(m_2)^b
\end{equation}
and perform it instead in the following two steps:
\begin{equation}
\begin{gathered}
    GL(N)\supset GL(M)\times GL(m_1)^b,\\
    GL(M)\supset GL(r)\times GL(m_2)^b.
\end{gathered}
\label{eq:nested-levi}
\end{equation}
The two steps correspond to matter systems with colored data
\begin{equation}
\begin{array}{c|ccc}
 & \text{Red} & \text{Blue} & \text{Black}\\ \hline
 \mathrm{I} & f_R & [1^M] & f_1\\
 \mathrm{II} & [1^M] & f_B & f_2
\end{array}
\end{equation}
and with the original values of $(b,P)$. One can gauge the two $SU(M)$ flavor
symmetries associated with the full blue puncture of sector I and the
full red puncture of sector II.

\paragraph{Composition of the representation sums.}

Let $X$ be the blue alphabet and $U_i$ the alphabet for the $i$th black
puncture, with the residue specializations included. We will use the
notation
\begin{equation}
    \mathscr B_b(U_i)
    =
    \left\{
        \widehat\omega_a U_{i,j}^{1/b}
        \ \middle|\
        0\leq a<b,\ 1\leq j\leq m_i
    \right\},
\end{equation}
with
\begin{equation}
    \widehat\omega_a
    =
    \exp\left[
        \frac{2\pi i}{b}
        \left(a-\frac{b-1}{2}\right)
    \right].
\end{equation}
The equivariant branching coefficients for the direct restriction are defined by the character identity
\begin{equation}
\begin{aligned}
    &s_\lambda\left(
        X,\mathscr B_b(U_1),\mathscr B_b(U_2)
    \right)\\
    &\qquad=
    \sum_{\mu,\nu_1,\nu_2}
    D^{\mathrm{dir},\lambda}_{\mu,\nu_1,\nu_2}
    s_\mu(X)s_{\nu_1}(U_1)s_{\nu_2}(U_2).
\end{aligned}
\end{equation}

For the intermediate block, introduce the alphabet
\begin{equation}
    A=\left(X,\mathscr B_b(U_2)\right),
    \qquad |A|=M,
\end{equation}
Here $|A|$ is the number of variables in the alphabet. Using the nested
Levi restriction \eqref{eq:nested-levi}, we have the two character identities
\begin{align}
    s_\lambda\left(A,\mathscr B_b(U_1)\right)
    &=
    \sum_{\alpha,\nu_1}
    D^{(1),\lambda}_{\alpha,\nu_1}
    s_\alpha(A)s_{\nu_1}(U_1),\\
    s_\alpha(A)
    &=
    \sum_{\mu,\nu_2}
    D^{(2),\alpha}_{\mu,\nu_2}
    s_\mu(X)s_{\nu_2}(U_2).
\end{align}
Inserting the second of these identities into the first, and comparing
coefficients, we get
\begin{equation}
  D^{\mathrm{dir},\lambda}_{\mu,\nu_1,\nu_2}
    =
    \sum_\alpha
    D^{(1),\lambda}_{\alpha,\nu_1}
    D^{(2),\alpha}_{\mu,\nu_2}.
    \label{eq:equivariant-branching-transitivity}
\end{equation}
We see that the equivariant coefficients compose just as in ordinary
branching. 

Recall that the exponent in the original wavefunction is
\begin{equation}
    \mathcal E_{\mathrm{dir}}
    =
    \frac{P}{b}
    \left[
        C_N(\lambda)-C_r(\mu)
        -bC_{m_1}(\nu_1)-bC_{m_2}(\nu_2)
    \right].
\end{equation}
The exponents associated with the two smaller theories are respectively
\begin{align}
    \mathcal E_1
    &=
    \frac{P}{b}
    \left[
        C_N(\lambda)-C_M(\alpha)
        -bC_{m_1}(\nu_1)
    \right],\\
    \mathcal E_2
    &=
    \frac{P}{b}
    \left[
        C_M(\alpha)-C_r(\mu)
        -bC_{m_2}(\nu_2)
    \right].
\end{align}
The intermediate Casimir appears with opposite signs and hence cancels:
\begin{equation}
  \mathcal E_{\mathrm{dir}}
    =
    \mathcal E_1+\mathcal E_2.
    \label{eq:relative-casimir-composition}
\end{equation}

Denote by $K_{\mathrm{ext}}$ the product of the external puncture factors and the
relative Heisenberg factors. The original index reads
\begin{equation}
\begin{aligned}
    \mathcal I_{\mathrm{direct}}
    ={}&
    K_{\mathrm{ext}}
    \sum_{\lambda,\mu,\nu_1,\nu_2}
    D^{\mathrm{dir},\lambda}_{\mu,\nu_1,\nu_2}
    q^{\mathcal E_{\mathrm{dir}}}\\
    &\qquad\times
    \chi_\lambda(a_R)
    s_\mu(X)s_{\nu_1}(U_1)s_{\nu_2}(U_2),
\end{aligned}
\label{eq:direct-index-before-gluing}
\end{equation}
with the red specialization included in $a_R$.

We now use the composition laws \eqref{eq:equivariant-branching-transitivity} and \eqref{eq:relative-casimir-composition} to rewrite the sum as
\begin{equation}
\begin{aligned}
    \mathcal I_{\mathrm{direct}}
    ={}&
    K_{\mathrm{ext}}\sum_\alpha
    \left[
        \sum_{\lambda,\nu_1}
        D^{(1),\lambda}_{\alpha,\nu_1}
        q^{\mathcal E_1}
        \chi_\lambda(a_R)s_{\nu_1}(U_1)
    \right]\\
    &\qquad\times
    \left[
        \sum_{\mu,\nu_2}
        D^{(2),\alpha}_{\mu,\nu_2}
        q^{\mathcal E_2}
        s_\mu(X)s_{\nu_2}(U_2)
    \right].
\end{aligned}
\label{eq:direct-index-factorization}
\end{equation}
Define the two functions
\begin{align}
    F_\alpha
    &=
    \sum_{\lambda,\nu_1}
    D^{(1),\lambda}_{\alpha,\nu_1}
    q^{\mathcal E_1}
    \chi_\lambda(a_R)s_{\nu_1}(U_1),\\
    G_\alpha(X,U_2)
    &=
    \sum_{\mu,\nu_2}
    D^{(2),\alpha}_{\mu,\nu_2}
    q^{\mathcal E_2}
    s_\mu(X)s_{\nu_2}(U_2),
\end{align}
in terms of which the index is
\begin{equation}
    \mathcal I_{\mathrm{direct}}
    =
    K_{\mathrm{ext}}\sum_\alpha
    F_\alpha G_\alpha(X,U_2).
    \label{eq:direct-index-FG}
\end{equation}

\paragraph{$SU(M)$ characters and determinant charges.}

To identify the gauge integral, one needs to distinguish the $GL(M)$
determinant charge of the intermediate weight from its $SU(M)$
representation label. We write
\begin{equation}
    A=wA_0,\qquad
    w^M=\det A,\qquad
    \det A_0=1.
\end{equation}
The corresponding external variables of sector II, normalized to
determinant one, are
\begin{equation}
    X_0=w^{-1}X,\qquad
    U_{2,0}=w^{-b}U_2.
    \label{eq:intermediate-center-fugacities}
\end{equation}
Decompose the highest weight as
\begin{equation}
    \alpha=\sigma+d\mathbf 1_M,
    \qquad \sigma_M=0,
\end{equation}
with $\sigma$ the $SU(M)$ label and $d$ the determinant shift.

For $z\in SU(M)$, the homogeneity of the Schur polynomial gives
\begin{equation}
    s_\alpha(wz)
    =
    w^{|\alpha|}\chi_\sigma(z).
    \label{eq:intermediate-GL-SU}
\end{equation}
Thus one does not integrate over the determinant charge in the $w$
gauging.

A determinant shift $\sigma\mapsto\sigma+d\mathbf 1_M$ of the representation of the second sector
induces the simultaneous shifts
\begin{equation}
    \mu\mapsto\mu+d\mathbf 1_r,
    \qquad
    \nu_2\mapsto\nu_2+d\mathbf 1_{m_2}.
\end{equation}
These shifts leave the equivariant branching coefficients invariant. The
same is true of the relative Casimir, as follows from
\begin{equation}
    C_n(\eta+d\mathbf 1_n)-C_n(\eta)
    =
    d|\eta|+\frac{nd^2}{2},
\end{equation}
together with
\begin{equation}
    |\alpha|=|\mu|+b|\nu_2|,
    \qquad
    M=r+bm_2.
\end{equation}
The normalized alphabet for the second sector has determinant one. We
thus have
\begin{equation}
    G_{\sigma+d\mathbf 1_M}(X,U_2)
    =
    w^{|\sigma+d\mathbf 1_M|}
    G_\sigma(X_0,U_{2,0}).
\end{equation}

Introduce the sum over determinant shifts
\begin{equation}
    \widetilde F_\sigma
    =
    \sum_d
    w^{|\sigma+d\mathbf 1_M|}
    F_{\sigma+d\mathbf 1_M},
\end{equation}
Then the direct expression for the index reads
\begin{equation}
  \mathcal I_{\mathrm{direct}}
    =
    K_{\mathrm{ext}}
    \sum_\sigma
    \widetilde F_\sigma
    G_\sigma(X_0,U_{2,0}).
    \label{eq:direct-index-SU-sum}
\end{equation}

\paragraph{Schur TQFT gluing.}

Recall that the full $SU(M)$ wavefunction is
\begin{equation}
    \psi_\sigma^{\mathrm{full}}(q,z)
    =
    K_M(q,z)\chi_\sigma(z),
\end{equation}
with
\begin{equation}
    K_M(q,z)
    =
    \operatorname{PE}\left[
        \frac{q}{1-q}\chi_{\mathrm{adj}}^{SU(M)}(z)
    \right].
\end{equation}
One can now identify the two matter indices as
\begin{align}
    \mathcal I_{\mathrm I}(q,z)
    &=
    K_{\mathrm{ext,I}}K_M(q,z)
    \sum_\sigma
    \widetilde F_\sigma\chi_\sigma(z),
    \label{eq:matter-index-I}\\
    \mathcal I_{\mathrm{II}}(q,z^{-1})
    &=
    K_{\mathrm{ext,II}}K_M(q,z^{-1})
    \sum_\tau
    G_\tau(X_0,U_{2,0})\chi_\tau(z^{-1}).
    \label{eq:matter-index-II}
\end{align}
The external factors appearing here obey
\begin{equation}
    K_{\mathrm{ext,I}}K_{\mathrm{ext,II}}
    =
    K_{\mathrm{ext}}.
\end{equation}

We also need the contribution of the $SU(M)$ vector multiplet to the index,
namely
\begin{equation}
    \mathcal I_{\mathrm{vec}}^{SU(M)}(q,z)
    =
    \operatorname{PE}\left[
        -\frac{2q}{1-q}\chi_{\mathrm{adj}}^{SU(M)}(z)
    \right].
\end{equation}
The two full-puncture prefactors are canceled by the vector multiplet:
\begin{equation}
    K_M(q,z)K_M(q,z^{-1})
    \mathcal I_{\mathrm{vec}}^{SU(M)}(q,z)
    =1.
    \label{eq:intermediate-K-cancellation}
\end{equation}
The gauge integral, using the expressions \eqref{eq:matter-index-I} and \eqref{eq:matter-index-II}, is
\begin{align}
    &\int_{SU(M)}d\mu(z)\,
    \mathcal I_{\mathrm{vec}}^{SU(M)}(q,z)
    \mathcal I_{\mathrm I}(q,z)
    \mathcal I_{\mathrm{II}}(q,z^{-1})
    \notag\\
    &\quad=
    K_{\mathrm{ext}}
    \sum_{\sigma,\tau}
    \widetilde F_\sigma G_\tau(X_0,U_{2,0})
    \int_{SU(M)}d\mu(z)\,
    \chi_\sigma(z)\chi_\tau(z^{-1})
    \notag\\
    &\quad=
    K_{\mathrm{ext}}
    \sum_{\sigma,\tau}
    \widetilde F_\sigma G_\tau(X_0,U_{2,0})
    \delta_{\sigma\tau}
    \notag\\
    &\quad=
    K_{\mathrm{ext}}
    \sum_\sigma
    \widetilde F_\sigma G_\sigma(X_0,U_{2,0})
    \notag\\
    &\quad=
    \mathcal I_{\mathrm{direct}},
    \label{eq:schur-tqft-character-gluing}
\end{align}
Here we used \eqref{eq:intermediate-K-cancellation} and the orthogonality of characters with the normalized
Haar measure. We thus arrive at the identity
\begin{equation}
    \begin{aligned}
    \mathcal I_{\mathrm{direct}}
    ={}&
    \int_{SU(M)}d\mu(z)\,
    \mathcal I_{\mathrm{vec}}^{SU(M)}(q,z)\\
    &\times
    \mathcal I_{\mathrm I}(q,z)
    \mathcal I_{\mathrm{II}}(q,z^{-1}).
    \end{aligned}
    \label{eq:general-relative-casimir-gauging}
\end{equation}

\paragraph{Conformal gauging.}

One can also check the conformal invariance of the gauging. From \eqref{eq:colored-flavor-levels},
the levels of the two intermediate full punctures are
\begin{equation}
    k_B=M+\frac{b}{P},
    \qquad
    k_R=M-\frac{b}{P}.
\end{equation}
Adding these two levels gives
\begin{equation}
    k_B+k_R
    =
    2M
    =
    2h^\vee_{SU(M)},
\end{equation}
This is the condition for conformal gauging in our convention for the
flavor central charges.

There is no difficulty in repeating the above argument for more black
punctures: the branching coefficients compose, the Casimirs of the
intermediate algebras cancel, and one uses the usual TQFT pairing at
every intermediate full puncture.

The sum of levels is also the one
required for conformal gauging. To interpret the identity as a
decomposition of a 4d SCFT, one has to know that the two matter sectors
themselves define SCFTs.
\subsection{Schur indices with non-Abelian blue and black punctures}
\label{subsec:voa-channel-checks}
\label{subsec:general-wavefunction-checks}

We compare the unflavored Schur indices obtained from the colored
wavefunction with those of regular three-punctured class-$S$ spheres.
In all colored examples below, $P=1$ and $k=1-b$. We evaluate the regular
indices independently using the Schur TQFT sum \cite{Gadde:2011ik,Gadde:2011uv}.
For every entry in the tables~\ref{tab:schur-r0-exceptional} and
\ref{tab:schur-r1-s-v}, the two calculations agree up to and including order \(q^4\).

\paragraph{$R_{0,n}$, $T_4$, and $E_7$.}
For $R_{0,n}$, take $n=r+b$, $N=r+2b$, $f_R=[1^N]$,
$f_B=[1^r]$, and $f_K=[1^2]$. The regular $A_{n-1}$ fixture has
Nahm partitions $[1^n],[1^n],[n-2,1,1]$
\cite{Chacaltana:2010ks,Buican:2019kba}.

For $T_4$ and $E_7$, take $N=8$, $b=2$, $f_B=[1^2]$, and
$f_K=[1^3]$. The red partitions $[2^2,1^4]$ and $[2^4]$ give
$T_4$ and $E_7$, respectively. Their regular $A_3$ fixtures have
Nahm partitions $([1^4],[1^4],[1^4])$ and $([1^4],[1^4],[2^2])$
\cite{Chacaltana:2010ks,Minahan:1996cj}.

\begin{table}[tbp]
\centering
\footnotesize
\setlength{\tabcolsep}{3pt}
\begin{tabular}{lrr|rrrrrrr}
\hline
Theory & $N$ & $b$ & $q$ & $q^{3/2}$ & $q^2$ & $q^{5/2}$
 & $q^3$ & $q^{7/2}$ & $q^4$ \\
\hline
$R_{0,4}$ & 6  & 2 & 66  & 140 & 2214  & 7728 & 55672   & 221508 & 1136571 \\
$R_{0,5}$ & 8  & 3 & 102 & 0   & 5760  & 0    & 226528  & 0      & 6828558 \\
$R_{0,6}$ & 9  & 3 & 146 & 0   & 10734 & 1848 & 529980  & 235488 & 19773519 \\
$R_{0,7}$ & 11 & 4 & 198 & 0   & 19704 & 0    & 1321056 & 0      & 67301298 \\
$T_4$     & 8  & 2 & 45  & 128 & 1295  & 5632 & 33117   & 148352 & 707340 \\
$E_7$     & 8  & 2 & 133 & 0   & 7505  & 0    & 254885  & 0      & 6093490 \\
\hline
\end{tabular}
\caption{Common unflavored Schur coefficients for $R_{0,n}$, $T_4$,
and $E_7$. The vacuum coefficient is one and the $q^{1/2}$ coefficient
vanishes in every row.}
\label{tab:schur-r0-exceptional}
\end{table}

\paragraph{$R_{1,n}$, $S_n$, and $V_n$.}
For $R_{1,n}$ and $S_n$, write the regular fixture as
$([1^n],Y,[n-m,K])$, where $m=|K|$. We use
\[
\begin{aligned}
R_{1,n}:\quad
Y&=[\lfloor n/2\rfloor,\lfloor(n-1)/2\rfloor,1],
& K&=[\lfloor(n-2)/2\rfloor,1,1],\\
S_n:\quad
Y&=[\lceil n/2\rceil,\lfloor n/2\rfloor],
& K&=[\lfloor(n-3)/2\rfloor,1,1,1].
\end{aligned}
\]
The colored data are $b=2$, $N=n-2+2m$, $f_B=[1^{n-2}]$,
$f_K=K$, and $f_R=\operatorname{sort}(Y\sqcup[m-1,m-1])$.

For $V_n$, the regular fixture has Nahm partitions
$([1^n],[1^n],[n-3,2,1])$ \cite{Chacaltana:2010ks}.
The colored data are
\[
N=n+b(n-2),\qquad
f_R=[(n-2)^b,n-3,2,1],\qquad
f_B=[1^{n-b}],\qquad f_K=[1^{n-1}],
\]
where $(n-2)^b$ denotes $b$ rows of length $n-2$. Both colored
realizations of $V_7$ agree with the same regular fixture.

\begin{table}[tbp]
\centering
\footnotesize
\setlength{\tabcolsep}{3pt}
\begin{tabular}{lrr|rrrrrrr}
\hline
Theory & $N$ & $b$ & $q$ & $q^{3/2}$ & $q^2$ & $q^{5/2}$
 & $q^3$ & $q^{7/2}$ & $q^4$ \\
\hline
$R_{1,5}$ & 9  & 2 & 57  & 140 & 1920 & 7812  & 54169  & 246372  & 1300113 \\
$R_{1,6}$ & 12 & 2 & 68  & 90  & 2695 & 6470  & 81729  & 258952  & 2075671 \\
$R_{1,7}$ & 13 & 2 & 85  & 76  & 3903 & 7118  & 130414 & 349130  & 3587417 \\
$R_{1,8}$ & 16 & 2 & 104 & 90  & 5607 & 9910  & 213739 & 561240  & 6587463 \\
$R_{1,9}$ & 17 & 2 & 125 & 110 & 8005 & 13970 & 357390 & 910536  & 12689213 \\
$S_6$     & 12 & 2 & 78  & 224 & 3579 & 17184 & 138602 & 745632  & 4596372 \\
$S_7$     & 15 & 2 & 89  & 126 & 4599 & 11952 & 180779 & 629010  & 5941623 \\
$S_8$     & 16 & 2 & 108 & 96  & 6265 & 11614 & 262347 & 729364  & 8981767 \\
$S_9$     & 19 & 2 & 129 & 110 & 8581 & 15158 & 400316 & 1068034 & 14975817 \\
$V_6$     & 14 & 2 & 72  & 76  & 2775 & 6000  & 79588  & 248698  & 1944123 \\
$V_7$     & 17 & 2 & 98  & 100 & 4952 & 9902  & 177634 & 508532  & 5182114 \\
$V_7$     & 22 & 3 & 98  & 100 & 4952 & 9902  & 177634 & 508532  & 5182114 \\
\hline
\end{tabular}
\caption{Common unflavored Schur coefficients for the $R_{1,n}$,
$S_n$, and $V_n$ examples. The vacuum coefficient is one and the
$q^{1/2}$ coefficient vanishes in every row.}
\label{tab:schur-r1-s-v}
\end{table}

\subsection{Extension to type \texorpdfstring{$D$}{D}}
\label{sec:D}

We now discuss the extension to $\mathfrak g=\mathfrak{so}_{2N}$.
The main difference from type $A$ is that the orthogonal form
pairs eigenspaces with opposite eigenvalues. This leads to
different Levi subalgebras for odd and even covering degrees.

Write $\mathfrak l_{\rm cov}$ for the centralizer of the leading
coefficient on the cover, and let $S$ be a lift of the monodromy
to $\operatorname{Spin}(2N)$. We propose
\begin{equation}
 \Psi_\lambda^{\rm irr}(q,g)
 =
 K_{\rm irr}(q,g)
 \operatorname{Tr}_{V_\lambda}
 \left[
 Sg\,q^{\frac{P}{b}
 (\widehat C_{\mathfrak g}-\widehat C_{\rm cov})}
 \right],
 \label{eq:D-general-conjecture}
\end{equation}
where $\lambda\in P_+(D_N)$ includes both half-spin
representations and $P=b+k$. 

\paragraph{Odd covering degree.}

For odd $b$, a nonzero eigenvalue orbit and its negative
are disjoint. The orthogonal form pairs the corresponding
eigenspaces, giving
\begin{equation}
 \mathfrak l_{\rm cov}
 =
 \mathfrak{so}_{2r}
 \oplus\bigoplus_i\mathfrak{gl}_{m_i}^{\oplus b},
 \qquad
 N=r+b\sum_i m_i.
\end{equation}
The monodromy cyclically permutes the $b$ general linear
factors associated with each packet. The branching
calculation is therefore analogous to type $A$, with
$\operatorname{Spin}(2N)$ characters replacing the
type-$A$ characters. Moreover, the two possible lifts
of the orthogonal monodromy to $\operatorname{Spin}(2N)$
are distinguished by the condition $S^b=1$, since $b$
is odd.

\paragraph{Even covering degree.}

For even $b$, the negative of an eigenvalue belongs to
the same orbit. Consequently, the cover Levi becomes
\begin{equation}
 \mathfrak l_{\rm cov}
 =
 \mathfrak{so}_{2r}
 \oplus\bigoplus_i
 \mathfrak{gl}_{m_i}^{\oplus b/2},
 \qquad
 N=r+\frac b2\sum_i m_i.
\end{equation}
The new feature is that after $b/2$ steps the monodromy
identifies a general linear block with its dual. Its
action on a block takes the form
\begin{equation}
 A\longmapsto -J_i A^T J_i^{-1},
 \qquad A\in\mathfrak{gl}_{m_i},
\end{equation}
where $J_i$ specifies the pairing with the dual space.
Thus the cover Levi alone does not determine the
monodromy action.

This also changes the character calculation. Ordinary
branching multiplicities must be replaced by traces of
the monodromy on the corresponding branching spaces:
\begin{equation}
 \operatorname{Tr}_{\mathcal M^\lambda_{\mu,\boldsymbol\nu}}
 (\widehat S).
\end{equation}
These are equivariant branching coefficients, or
twining branching coefficients. Their computation
requires both the duality identifications $J_i$ and
the induced action on the branching spaces.

There are further global issues. For even $b$, the two
lifts $S$ and $-S$ to $\operatorname{Spin}(2N)$ satisfy
the same order condition and act differently on the
half-spin representations. In addition, the degree-$N$
Pfaffian invariant is not determined, including its
sign, by the characteristic polynomial alone. This is
related to the distinction between the two very-even
nilpotent orbits. The Spin lift and the Pfaffian
orientation are distinct pieces of data and must be
specified separately.

A complete even-cover prescription must therefore
determine the orthogonal descent, its action on the
branching spaces, the Spin lift and the Pfaffian
orientation, together with the compatible residue
specialization. We do not yet have a general procedure
to derive all these data from the irregular Hitchin
type.

\paragraph{Boundary-admissible check.}

We can nevertheless test the conjecture in the
boundary-admissible case. For $b=h^\vee=2N-2$, the
cover Levi is the Cartan algebra and the monodromy
acts as a Coxeter element. Choose the principal lift
corresponding to
\begin{equation}
 c=\exp\left(\frac{2\pi i\rho^\vee}{h^\vee}\right).
\end{equation}
The wavefunction reduces to
\begin{equation}
 \Psi_\lambda^{\rm irr}(q)
 =
 q^{\frac{P}{h^\vee}C_{\mathfrak g}(\lambda)}
 \chi_\lambda(c).
\end{equation}
Using the identity,
\begin{equation}
 \sum_{\lambda\in P_+(D_N)}
 \chi_\lambda(a)\chi_\lambda(c)
 q^{\frac{P}{h^\vee}C_{\mathfrak g}(\lambda)}
 =
 \operatorname{PE}\left[
 -\frac{q^P}{1-q^P}\chi_{\rm adj}(a)
 \right],
\end{equation}
and including the full red wavefunction, we obtain
\begin{equation}
 \mathcal I(q,a)
 =
 \operatorname{PE}\left[
 \frac{q-q^P}{(1-q)(1-q^P)}
 \chi_{\rm adj}(a)
 \right].
\end{equation}
This is the affine vacuum character at level
\begin{equation}
 \kappa=-h^\vee+\frac{h^\vee}{P},
 \qquad \gcd(P,h^\vee)=1.
\end{equation}
The same specialization gives the boundary-admissible
$W$-algebra characters after regular puncture closure.

This check supports the boundary-admissible specialization,
but does not resolve the general even-cover problem.
In particular, the orthogonal descent and the associated
twining branching coefficients remain open.

\section{Discussion}

In this paper we proposed a Schur TQFT wavefunction for a class of
type-$A$ AD theories with general semisimple irregular data, including a
blue puncture and several black punctures. The representation sum uses
the cyclic action on Levi branching spaces and the difference of two
Casimirs. Its regular semisimple limits reproduce known formulas, and we
tested the more general expression using regular class-$S$ fixtures. We also
computed the growth of the index using a heat kernel and obtained a
local formula for the central charges under the rank and anomaly
assumptions discussed above. The composition law of the equivariant
branching coefficients gives the decomposition of the wavefunctions
under conformal gauging. Finally, we proposed a generalization to type
$D$ and explained the extra problem with even covering degrees.

There are several questions which we hope to study in future work:
\begin{itemize}

\item \textit{Four-dimensional mirror symmetry.}
Recent work on four-dimensional mirror symmetry has established
a relation between the fixed-point varieties of the Coulomb branch
of the circle-compactified theory and the modular data of the
associated VOA. This correspondence has been further explored
for $A_1$ class S theories, including the role of
defects and Coulomb branch geometry
\cite{Neitzke:2017cxz,Fredrickson:2017jcf,Shan:2023xtw,Pan:2024hcz,Pan:2024epf,Shan:2024yas,Li:2025nhc,Xie:2026xxg}.
It would be interesting to investigate how our Schur TQFT
wavefunctions fit into this framework.

\item \textit{Extension to types $B$, $C$, $D$ and $E$.}
We would like to generalize the wavefunction to the other classical Lie
algebras. In doing so one needs to understand the descent data for even
covers and their effect on the orthogonal and symplectic character
decompositions.

\item \textit{Surface defects and Wilson lines.}
Here we have considered the vacuum character of the Schur VOA. By
including surface defects one should be able to compute characters of
other modules. One may also study the relation to Wilson lines under
three-dimensional mirror symmetry \cite{Cordova:2017mhb,Nishinaka:2018zwq,Li:2025nhc}.

\item \textit{Exact Schur index formulas.}
Another question is whether one can perform the representation sums
explicitly, as in the boundary admissible case. It would be useful to
have such formulas for affine and $W$-algebras, for example in studying
their modular properties \cite{Pan:2025vyu,Pan:2021mrw,Zheng:2022zkm,Guo:2023mkn}.

\end{itemize}

\acknowledgments
We thank Wenbin Yan for helpful discussions. PY is supported by National Key R\&D Program of China (No. 2025YFA1017400).

  \bibliographystyle{JHEP}
\bibliography{FM}

@article{Chacaltana:2010ks,
      author         = "Chacaltana, Oscar and Distler, Jacques",
      title          = "{Tinkertoys for Gaiotto Duality}",
      journal        = "JHEP",
      volume         = "11",
      year           = "2010",
      pages          = "099",
      doi            = "10.1007/JHEP11(2010)099",
      eprint         = "1008.5203",
      archivePrefix  = "arXiv",
      primaryClass   = "hep-th",
      reportNumber   = "UTTG-11-10, TCC-020-10",
      SLACcitation   = "%%CITATION = ARXIV:1008.5203;%%"
}

@article{Gaiotto:2009we,
      author         = "Gaiotto, Davide",
      title          = "{N=2 dualities}",
      journal        = "JHEP",
      volume         = "08",
      year           = "2012",
      pages          = "034",
      doi            = "10.1007/JHEP08(2012)034",
      eprint         = "0904.2715",
      archivePrefix  = "arXiv",
      primaryClass   = "hep-th",
      SLACcitation   = "%%CITATION = ARXIV:0904.2715;%%"
}

@article{Argyres:1995jj,
    author = "Argyres, Philip C. and Douglas, Michael R.",
    title = "{New phenomena in SU(3) supersymmetric gauge theory}",
    eprint = "hep-th/9505062",
    archivePrefix = "arXiv",
    reportNumber = "IASSNS-HEP-95-31, RU-95-28",
    doi = "10.1016/0550-3213(95)00281-V",
    journal = "Nucl. Phys. B",
    volume = "448",
    pages = "93--126",
    year = "1995"
}

@article{Xie:2012hs,
    author = "Xie, Dan",
    title = "{General Argyres-Douglas Theory}",
    eprint = "1204.2270",
    archivePrefix = "arXiv",
    primaryClass = "hep-th",
    doi = "10.1007/JHEP01(2013)100",
    journal = "JHEP",
    volume = "01",
    pages = "100",
    year = "2013"
}

@article{Gaiotto:2009hg,
    author = "Gaiotto, Davide and Moore, Gregory W. and Neitzke, Andrew",
    title = "{Wall-crossing, Hitchin systems, and the WKB approximation}",
    eprint = "0907.3987",
    archivePrefix = "arXiv",
    primaryClass = "hep-th",
    doi = "10.1016/j.aim.2012.09.027",
    journal = "Adv. Math.",
    volume = "234",
    pages = "239--403",
    year = "2013"
}

@article{Shapere:2008zf,
    author = "Shapere, Alfred D. and Tachikawa, Yuji",
    title = "{Central charges of N=2 superconformal field theories in four dimensions}",
    eprint = "0804.1957",
    archivePrefix = "arXiv",
    primaryClass = "hep-th",
    doi = "10.1088/1126-6708/2008/09/109",
    journal = "JHEP",
    volume = "09",
    pages = "109",
    year = "2008"
}

@Article{Buican:2015ina,
  author        = {Buican, Matthew and Nishinaka, Takahiro},
  title         = {{On the superconformal index of Argyres--Douglas theories}},
  journal       = {J. Phys. A},
  year          = {2016},
  volume        = {49},
  number        = {1},
  pages         = {015401},
  archiveprefix = {arXiv},
  doi           = {10.1088/1751-8113/49/1/015401},
  eprint        = {1505.05884},
  primaryclass  = {hep-th},
  reportnumber  = {RU-NHETC-2015-01},
}

@article{Beem:2013sza,
    author = "Beem, Christopher and Lemos, Madalena and Liendo, Pedro and Peelaers, Wolfger and Rastelli, Leonardo and van Rees, Balt C.",
    title = "{Infinite Chiral Symmetry in Four Dimensions}",
    eprint = "1312.5344",
    archivePrefix = "arXiv",
    primaryClass = "hep-th",
    reportNumber = "YITP-SB-13-45, CERN-PH-TH-2013-311, HU-EP-13-78",
    doi = "10.1007/s00220-014-2272-x",
    journal = "Commun. Math. Phys.",
    volume = "336",
    number = "3",
    pages = "1359--1433",
    year = "2015"
}

@article{Xie:2021ewm,
    author = "Xie, Dan",
    title = "{3d mirror for Argyres-Douglas theories}",
    eprint = "2107.05258",
    archivePrefix = "arXiv",
    primaryClass = "hep-th",
    month = "7",
    year = "2021"
}

@article{Xie:2019zlb,
    author = "Xie, Dan and Yan, Wenbin",
    title = "{Schur sector of Argyres-Douglas theory and $W$-algebra}",
    eprint = "1904.09094",
    archivePrefix = "arXiv",
    primaryClass = "hep-th",
    doi = "10.21468/SciPostPhys.10.3.080",
    journal = "SciPost Phys.",
    volume = "10",
    number = "3",
    pages = "080",
    year = "2021"
}

@article{Li:2022njl,
    author = "Li, Bohan and Xie, Dan and Yan, Wenbin",
    title = "{On low rank 4d $ \mathcal{N} $ = 2 SCFTs}",
    eprint = "2212.03089",
    archivePrefix = "arXiv",
    primaryClass = "hep-th",
    doi = "10.1007/JHEP05(2023)132",
    journal = "JHEP",
    volume = "05",
    pages = "132",
    year = "2023"
}

@article{Song:2017oew,
    author = "Song, Jaewon and Xie, Dan and Yan, Wenbin",
    title = "{Vertex operator algebras of Argyres-Douglas theories from M5-branes}",
    eprint = "1706.01607",
    archivePrefix = "arXiv",
    primaryClass = "hep-th",
    reportNumber = "KIAS-P17032",
    doi = "10.1007/JHEP12(2017)123",
    journal = "JHEP",
    volume = "12",
    pages = "123",
    year = "2017"
}

@article{Xie:2017vaf,
    author = "Xie, Dan and Yau, Shing-Tung",
    title = "{Argyres-Douglas matter and N=2 dualities}",
    eprint = "1701.01123",
    archivePrefix = "arXiv",
    primaryClass = "hep-th",
    month = "1",
    year = "2017"
}

@article{Xie:2017aqx,
    author = "Xie, Dan and Ye, Ke",
    title = "{Argyres-Douglas matter and S-duality: Part II}",
    eprint = "1711.06684",
    archivePrefix = "arXiv",
    primaryClass = "hep-th",
    doi = "10.1007/JHEP03(2018)186",
    journal = "JHEP",
    volume = "03",
    pages = "186",
    year = "2018"
}

@article{Xie:2016evu,
    author = "Xie, Dan and Yan, Wenbin and Yau, Shing-Tung",
    title = "{Chiral algebra of the Argyres-Douglas theory from M5 branes}",
    eprint = "1604.02155",
    archivePrefix = "arXiv",
    primaryClass = "hep-th",
    doi = "10.1103/PhysRevD.103.065003",
    journal = "Phys. Rev. D",
    volume = "103",
    number = "6",
    pages = "065003",
    year = "2021"
}

@article{Chacaltana:2012zy,
    author = "Chacaltana, Oscar and Distler, Jacques and Tachikawa, Yuji",
    title = "{Nilpotent orbits and codimension-two defects of 6d N=(2,0) theories}",
    eprint = "1203.2930",
    archivePrefix = "arXiv",
    primaryClass = "hep-th",
    reportNumber = "ICTP-SAIFR-2012-002, IPMU-12-0026, UTTG-04-12, TCC-004-12",
    doi = "10.1142/S0217751X1340006X",
    journal = "Int. J. Mod. Phys. A",
    volume = "28",
    pages = "1340006",
    year = "2013"
}

@article{Neitzke:2017cxz,
    author = "Neitzke, Andrew and Yan, Fei",
    title = "{Line defect Schur indices, Verlinde algebras and $U(1)_r$ fixed points}",
    eprint = "1708.05323",
    archivePrefix = "arXiv",
    primaryClass = "hep-th",
    reportNumber = "UTTG-05-17",
    doi = "10.1007/JHEP11(2017)035",
    journal = "JHEP",
    volume = "11",
    pages = "035",
    year = "2017"
}

@article{Cordova:2017mhb,
    author = "Cordova, Clay and Gaiotto, Davide and Shao, Shu-Heng",
    title = "{Surface Defects and Chiral Algebras}",
    eprint = "1704.01955",
    archivePrefix = "arXiv",
    primaryClass = "hep-th",
    doi = "10.1007/JHEP05(2017)140",
    journal = "JHEP",
    volume = "05",
    pages = "140",
    year = "2017"
}

@article{Beem:2023ofp,
    author = "Beem, Christopher and Martone, Mario and Sacchi, Matteo and Singh, Palash and Stedman, Jake",
    title = "{Simplifying the Type $A$ Argyres-Douglas Landscape}",
    eprint = "2311.12123",
    archivePrefix = "arXiv",
    primaryClass = "hep-th",
    month = "11",
    year = "2023"
}

@article{Shan:2023xtw,
    author = "Shan, Peng and Xie, Dan and Yan, Wenbin",
    title = "{Mirror symmetry for circle compactified 4d $\mathcal{N}=2$ SCFTs}",
    eprint = "2306.15214",
    archivePrefix = "arXiv",
    primaryClass = "hep-th",
    month = "6",
    year = "2023"
}

@article{Gadde:2011uv,
    author = "Gadde, Abhijit and Rastelli, Leonardo and Razamat, Shlomo S. and Yan, Wenbin",
    title = "{Gauge Theories and Macdonald Polynomials}",
    eprint = "1110.3740",
    archivePrefix = "arXiv",
    primaryClass = "hep-th",
    reportNumber = "YITP-SB-11-30",
    doi = "10.1007/s00220-012-1607-8",
    journal = "Commun. Math. Phys.",
    volume = "319",
    pages = "147--193",
    year = "2013"
}

@article{Song:2015wta,
    author = "Song, Jaewon",
    title = "{Superconformal indices of generalized Argyres-Douglas theories from 2d TQFT}",
    eprint = "1509.06730",
    archivePrefix = "arXiv",
    primaryClass = "hep-th",
    doi = "10.1007/JHEP02(2016)045",
    journal = "JHEP",
    volume = "02",
    pages = "045",
    year = "2016"
}

@article{Gadde:2011ik,
    author = "Gadde, Abhijit and Rastelli, Leonardo and Razamat, Shlomo S. and Yan, Wenbin",
    title = "{The 4d Superconformal Index from q-deformed 2d Yang-Mills}",
    eprint = "1104.3850",
    archivePrefix = "arXiv",
    primaryClass = "hep-th",
    reportNumber = "YITP-SB-11-13",
    doi = "10.1103/PhysRevLett.106.241602",
    journal = "Phys. Rev. Lett.",
    volume = "106",
    pages = "241602",
    year = "2011"
}

@article{Buican:2017uka,
    author = "Buican, Matthew and Nishinaka, Takahiro",
    title = "{On Irregular Singularity Wave Functions and Superconformal Indices}",
    eprint = "1705.07173",
    archivePrefix = "arXiv",
    primaryClass = "hep-th",
    reportNumber = "QMUL-PH-17-XX",
    doi = "10.1007/JHEP09(2017)066",
    journal = "JHEP",
    volume = "09",
    pages = "066",
    year = "2017"
}

@article{Nishinaka:2018zwq,
    author = "Nishinaka, Takahiro and Sasa, Shinya and Zhu, Rui-Dong",
    title = "{On the Correspondence between Surface Operators in Argyres-Douglas Theories and Modules of Chiral Algebra}",
    eprint = "1811.11772",
    archivePrefix = "arXiv",
    primaryClass = "hep-th",
    reportNumber = "UT-18-27",
    doi = "10.1007/JHEP03(2019)091",
    journal = "JHEP",
    volume = "03",
    pages = "091",
    year = "2019"
}

@article{Pan:2021mrw,
    author = "Pan, Yiwen and Peelaers, Wolfger",
    title = "{Exact Schur index in closed form}",
    eprint = "2112.09705",
    archivePrefix = "arXiv",
    primaryClass = "hep-th",
    doi = "10.1103/PhysRevD.106.045017",
    journal = "Phys. Rev. D",
    volume = "106",
    number = "4",
    pages = "045017",
    year = "2022"
}

@article{Guo:2023mkn,
    author = "Guo, Zhaoting and Li, Yutong and Pan, Yiwen and Wang, Yufan",
    title = "{N=2
N=2 Schur index and line operators}",
    eprint = "2307.15650",
    archivePrefix = "arXiv",
    primaryClass = "hep-th",
    doi = "10.1103/PhysRevD.108.106002",
    journal = "Phys. Rev. D",
    volume = "108",
    number = "10",
    pages = "106002",
    year = "2023"
}

@article{Pan:2024hcz,
    author = "Pan, Yiwen and Yan, Wenbin",
    title = "{Mirror symmetry for circle compactified 4d $A_1$ class-$S$ theories}",
    eprint = "2410.15695",
    archivePrefix = "arXiv",
    primaryClass = "hep-th",
    month = "10",
    year = "2024"
}

@article{Pan:2024epf,
    author = "Pan, Yiwen and Yan, Wenbin",
    title = "{Mirror symmetry for 4d $A_1$ class-$\mathcal{S}$ theories: modularity, defects and Coulomb branch}",
    eprint = "2412.03155",
    archivePrefix = "arXiv",
    primaryClass = "hep-th",
    month = "12",
    year = "2024"
}

@article{Li:2025nhc,
    author = "Li, Yutong and Pan, Yiwen and Yan, Wenbin",
    title = "{Chiral algebra, Wilson lines, and mixed Hodge structure of Coulomb branch}",
    eprint = "2510.03888",
    archivePrefix = "arXiv",
    primaryClass = "hep-th",
    month = "10",
    year = "2025"
}

@article{Minahan:1996cj,
    author = "Minahan, Joseph A. and Nemeschansky, Dennis",
    title = "{Superconformal fixed points with E(n) global symmetry}",
    eprint = "hep-th/9610076",
    archivePrefix = "arXiv",
    reportNumber = "USC-96-23",
    doi = "10.1016/S0550-3213(97)00039-4",
    journal = "Nucl. Phys. B",
    volume = "489",
    pages = "24--46",
    year = "1997"
}

@article{Buican:2019kba,
    author = "Buican, Matthew and Li, Linfeng and Nishinaka, Takahiro",
    title = "{Peculiar Index Relations, 2D TQFT, and Universality of SUSY Enhancement}",
    eprint = "1907.01579",
    archivePrefix = "arXiv",
    primaryClass = "hep-th",
    reportNumber = "QMUL-PH-19-16",
    doi = "10.1007/JHEP01(2020)187",
    journal = "JHEP",
    volume = "01",
    pages = "187",
    year = "2020"
}

@article{Pan:2025vyu,
    author = "Pan, Yiwen and Yang, Peihe",
    title = "{Exact Schur index in closed form for non-Lagrangian theories}",
    eprint = "2509.20439",
    archivePrefix = "arXiv",
    primaryClass = "hep-th",
    doi = "10.1103/4n8q-cpmb",
    journal = "Phys. Rev. D",
    volume = "113",
    number = "4",
    pages = "045007",
    year = "2026"
}

@article{barilari2012small,
  title={Small-time heat kernel asymptotics at the sub-Riemannian cut locus},
  author={Barilari, Davide and Boscain, Ugo and Neel, Robert W},
  journal={Journal of Differential Geometry},
  volume={92},
  number={3},
  pages={373--416},
  year={2012},
  publisher={Lehigh University}
}

@article{Lu:2025ecb,
    author = {L{\"u}, Yongchao},
    title = "{Macdonald Identities and Exact Formulas for Superconformal Indices in Super Yang-Mills Theories}",
    eprint = "2511.08468",
    archivePrefix = "arXiv",
    primaryClass = "hep-th",
    month = "11",
    year = "2025"
}

@article{kac2003quantum,
  title={Quantum reduction for affine superalgebras},
  author={Kac, Victor G and Roan, Shi-Shyr and Wakimoto, Minoru},
  journal={arXiv preprint math-ph/0302015},
  year={2003}
}

@article{Xie:2026xxg,
    author = "Xie, Dan",
    title = "{On the Representation Theory of Non-Admissible $W$-Algebras: Part I}",
    eprint = "2606.16714",
    archivePrefix = "arXiv",
    primaryClass = "hep-th",
    month = "6",
    year = "2026"
}

@article{Shan:2024yas,
    author = "Shan, Peng and Xie, Dan and Yan, Wenbin",
    title = "{Modularity for $\mathcal{W}$-algebras and affine Springer fibres}",
    eprint = "2404.00760",
    archivePrefix = "arXiv",
    primaryClass = "math.RT",
    month = "3",
    year = "2024"
}

@article{Zheng:2022zkm,
    author = "Zheng, Haocong and Pan, Yiwen and Wang, Yufan",
    title = "{Surface defects, flavored modular differential equations, and modularity}",
    eprint = "2207.10463",
    archivePrefix = "arXiv",
    primaryClass = "hep-th",
    doi = "10.1103/PhysRevD.106.105020",
    journal = "Phys. Rev. D",
    volume = "106",
    number = "10",
    pages = "105020",
    year = "2022"
}

@article{Fredrickson:2017jcf,
    author = "Fredrickson, Laura and Neitzke, Andrew",
    title = "{From $S^1$-fixed points to $\mathcal{W}$-algebra representations}",
    eprint = "1709.06142",
    archivePrefix = "arXiv",
    primaryClass = "math.DG",
    month = "9",
    year = "2017"
}

@article{Bonelli:2011aa,
    author = "Bonelli, Giulio and Maruyoshi, Kazunobu and Tanzini, Alessandro",
    title = "{Wild Quiver Gauge Theories}",
    eprint = "1112.1691",
    archivePrefix = "arXiv",
    primaryClass = "hep-th",
    reportNumber = "SISSA-65-2011-EP-FM",
    doi = "10.1007/JHEP02(2012)031",
    journal = "JHEP",
    volume = "02",
    pages = "031",
    year = "2012"
}
\end{document}